\documentclass[11pt]{article}
\usepackage[margin=1in]{geometry}
\usepackage{mathtools,amssymb,amsthm}
\usepackage{booktabs,multirow,float}
\usepackage{tikz}
\usepackage{natbib}
\usepackage{microtype}
\usepackage[hidelinks]{hyperref}
\allowdisplaybreaks
\newtheorem{theorem}{Theorem}
\newtheorem{lemma}{Lemma}

\definecolor{ink}{HTML}{312539}
\definecolor{sea}{HTML}{1756B0}
\definecolor{rust}{HTML}{A12870}
\definecolor{slate}{HTML}{55602A}

\newcommand{\OPT}{\operatorname{OPT}}
\newcommand{\NP}{\mathsf{NP}}
\newcommand{\SUB}{\mathsf{SUBEXP}}
\newcommand{\E}{\mathbb E}
\newcommand{\eps}{\varepsilon}
\newcommand{\YES}{\text{\normalfont\sffamily YES}}
\newcommand{\NO}{\text{\normalfont\sffamily NO}}
\newcommand{\ph}{\varphi}
\newcommand{\Var}{\operatorname{Var}}
\newcommand{\lab}[1]{\paragraph{#1.}}

\title{Directed $k$-Tour, $k$-Stroll, and Orienteering:\\ Constant-Factor Approximations and the Effect of Time Windows}
\author{Jingyang Zhao\thanks{Kyung Hee University. Email: \texttt{jingyangzhao1020@gmail.com}.}
\and
Mingyu Xiao\thanks{University of Electronic Science and Technology of China. Email: \texttt{myxiao@uestc.edu.cn}.}}
\date{}

\begin{document}
\maketitle

\begin{abstract}
We give deterministic polynomial-time constant-factor approximations for directed quota tour, directed quota stroll, minimum excess and orienteering, allowing nonnegative prizes. Our algorithm matches the prize of an optimal walk of length at most $B$ between prescribed endpoints using length $O(B)$. For tours, we organize the cycles of a circulation in a forest. Euler tours of the pruned trees separate repeated visits. A greedy rule spreads them over a list of tours. The shortest tour and one additional segment suffice. For strolls, a local test rules out double counting across the entire walk. A known reduction then restores the strict orienteering budget.

For orienteering with one time window per customer, we give an $O(\sqrt{\log n/\log\log n})$ approximation on directed and undirected graphs with $n$ customers. A shifted grid bounds the cost of specifying where to cut the walk. Each trial either builds a walk or tightens one integer bound. For unit prizes $n$ can be replaced by the optimum. The order is tight under $\NP\not\subseteq\SUB$, even for laminar windows on an ultrametric. Here $\SUB=\bigcap_{\gamma>0}\mathsf{DTIME}(2^{\mathcal L^\gamma})$, where $\mathcal L$ is the input bit length. No constant-factor approximation exists unless $\mathsf P=\NP$.

\end{abstract}

\section{Introduction}\label{sec:main}
A route in a directed graph can be short in one direction and very long in reverse. This makes it difficult to use an algorithm for round trips when the destination differs from the starting point. 
Even on a round trip, the traveler may have to pass a junction many times. 
Each traversal costs time, but the junction pays its prize only once.

Let $G=(V,E)$ be a directed graph with $n=|V|$ vertices (also called sites), arc lengths $\ell:E\to\mathbb{Q}_{\ge0}$, prizes $w:V\to\mathbb{Q}_{\ge0}$ and prescribed endpoints $s,t$, possibly equal. Each vertex $v\in V$ represents a customer with prize $w_v=w(v)$. Let $d:V\times V\to\mathbb{Q}_{\ge0}\cup\{\infty\}$ give shortest-path distances induced by $\ell$, with $d(u,v)=\infty$ if $v$ is unreachable from $u$. A \emph{stroll} is an $s$--$t$ walk. A \emph{tour} is a stroll with $s=t=r$, where $r$ is the root. We allow repeated visits. Write $d(P)$ for the sum of the arc lengths of $P$ and $w(P)$ for the sum of prizes of its distinct sites, including its endpoints. For a set of sites $U$, write $w(U)=\sum_{v\in U}w_v$.
A directed metric is a function $c:V\times V\to\mathbb{Q}_{\ge0}$ satisfying the triangle inequality and $c(v,v)=0$.

For a prize quota $Q\in\mathbb{Q}_{\ge0}$ and a length budget $B\in\mathbb{Q}_{\ge0}$, we first study four routing problems. The first three require prize at least $Q$, while orienteering maximizes prize within budget $B$.

\begin{center}
\small
\begin{tabular}{lll}
\toprule
Problem & Constraint & Objective\\
\midrule
Quota tour      & $s=t$, \ $w(P)\ge Q$ & Minimize $d(P)$\\
Quota stroll    & $w(P)\ge Q$ & Minimize $d(P)$\\
Minimum excess  & $w(P)\ge Q$ & Minimize $d(P)-d(s,t)$\\
Orienteering    & $d(P)\le B$ & Maximize $w(P)$\\
\bottomrule
\end{tabular}
\end{center}

With unit prizes and $Q=k$, quota tour and quota stroll are directed $k$-Tour and directed $k$-Stroll.
For ordinary orienteering and a feasible budget $B$, the optimum prize is
\[
F_{s,t}(B)=\max\{w(P): P\text{ is an }s\text{--}t\text{ walk with }d(P)\le B\}.
\]

Deadline TSP extends rooted orienteering, with a prescribed start and free endpoint, by giving each customer a deadline; a customer contributes its prize only if visited by its deadline. Orienteering with time windows (OTW) further allows each customer to have a release time. Customer $v$ has a closed window $[R_v,D_v]$. In the point-to-point version we consider, the walk starts at $s$ at time zero, may wait at any site, and must reach $t$ by time $B$. Both travel and waiting count against the budget. Service is instantaneous. A customer contributes its prize once if served at its site during its window. The goal is to maximize the total prize of customers served. Thus, when all release times are zero, OTW becomes the point-to-point version of deadline TSP, and when all windows are $[0,B]$, it becomes ordinary orienteering.

Write $\OPT$ for the optimum prize of the maximization problem under discussion. All logarithms are base two.

\subsection{Related work}
\lab{Quota tours and strolls}
Early approximation ratios for the related undirected $k$-MST problem grew with $k$~\citep{conference:ravi:SODA:94,conference:awerbuch:STOC:95}. \citet{conference:blum:STOC:96} gave a constant-factor approximation for $k$-MST, with applications to quota tours.

For undirected graphs with unit prizes, \citet{conference:garg:FOCS:96} gave a $3$-approximation for rooted $k$-Tour, and \citet{conference:arora:SODA:00} improved the factor to $2+\eps$. Later, \citet{conference:garg:STOC:05} obtained the best-known $2$-approximation. For $k$-Stroll, \citet{conference:chaudhuri:FOCS:03} obtained a $(2+\eps)$-approximation.
For directed graphs, \citet{journal:bateni:ALG:13} gave an $O(\beta\log k)$ approximation for directed $k$-Stroll using a $\beta$-approximation for rooted directed $k$-Tour. They also obtained an $O(\beta_{\rm HK}\log n)$ bound for the latter problem, where $\beta_{\rm HK}=O(1)$ is a rounding factor for the Held--Karp relaxation of asymmetric TSP~\citep{journal:svensson:JACM:20,book:traub:BOOK:24}. Earlier, \citet{journal:chekuri:TALG:12} gave an $O(\log^3 k)$-approximation for directed $k$-Tour. Together, these results imply an $O(\min\{\log n,\log^3 k\})$-approximation for directed $k$-Tour and an $O(\min\{\log n\log k,\log^4 k\})$-approximation for directed $k$-Stroll.

\lab{Minimum excess}
\citet{journal:blum:SICOMP:07} introduced the minimum-excess problem and gave a $(2+\eps)$-approximation for unit prizes on undirected graphs. For unit prizes on directed graphs, \citet{journal:chekuri:TALG:12} showed that a $\beta$-approximation for $k$-Stroll yields a $(2\beta-1)$-approximation for minimum excess.

\lab{Orienteering}
On undirected graphs with unit prizes, \citet{journal:blum:SICOMP:07} gave a $4$-approximation for rooted orienteering, where only the start is fixed. Point-to-point orienteering also fixes the end of the walk. \citet{conference:bansal:STOC:04} gave a $3$-approximation for this version, and \citet{journal:chekuri:TALG:12} improved the factor to $2+\eps$.
For directed point-to-point orienteering with unit prizes, \citet{journal:nagarajan:ALG:11} related the problem to directed $k$-TSP and minimum-ratio ATSP. Combined with the constant-factor Held--Karp rounding of \citet{journal:svensson:JACM:20}, their approach yields an $O(\log n)$-approximation. \citet{journal:chekuri:TALG:12} gave an $O(\log^2\OPT)$-approximation, where $\OPT$ is the optimum number of customers served. Together, these results give an $O(\min\{\log n,\log^2\OPT\})$-approximation.

\lab{Deadline TSP}
On undirected metrics, \citet{conference:bansal:STOC:04} gave an $O(\log n)$-approximation for paths with a prescribed start. \citet{conference:friggstad:ICALP:21} later obtained a constant-factor approximation in time $n^{O(\log(n\Delta))}$, where $\Delta$ bounds the integer distances. For directed graphs, \citet{journal:chekuri:TALG:12} gave an $O(\log^3\OPT)$-approximation for the unit-prize problem. The reduction of \citet{conference:bansal:STOC:04}, adapted to directed metrics by \citet{journal:nagarajan:ALG:11} and combined with the $O(\log n)$ bound for orienteering, yields an $O(\log^2 n)$-approximation for the rooted version.

\lab{Orienteering with time windows}
On undirected metrics, \citet{conference:bansal:STOC:04} gave an $O(\log^2 n)$-approximation for paths with a prescribed start and free endpoint. For unit prizes, \citet{conference:chekuri:FOCS:05} obtained an $O(\log\OPT)$-approximation in quasi-polynomial time on directed graphs. \citet{journal:chekuri:TALG:12} gave a polynomial-time $O(\log^4\OPT)$-approximation for directed graphs and a bound that also depends on the ratio of the longest to shortest window. They conjectured a polynomial-time $O(\log\OPT)$-approximation. For the rooted version with a free endpoint, the reduction of \citet{conference:bansal:STOC:04}, adapted to directed metrics by \citet{journal:nagarajan:ALG:11} and combined with the $O(\log n)$ bound for orienteering, gives an $O(\log^3 n)$-approximation. For multiple windows per customer, \citet{conference:garg:SODA:21} ruled out an $o(\log\log n/\log\log\log n)$-approximation even on trees, unless $\NP\subseteq\mathsf{DTIME}(n^{O(\log n)})$.

\subsection{Our results}\label{sec:results}

We study quota tours, quota strolls, minimum excess and orienteering on directed graphs with nonnegative prizes. We also consider orienteering with time windows on directed graphs.

\begin{theorem}\label{th:direct}
On directed graphs with nonnegative prizes, quota tour, quota stroll, minimum excess and orienteering admit deterministic polynomial-time constant-factor approximations.
\end{theorem}

For OTW, let $\ph(x)=\sqrt{\log x/\log\log x}$.

\begin{theorem}\label{th:main}
On directed and undirected graphs with nonnegative prizes, OTW admits a deterministic polynomial-time $O(\ph(k))$-approximation, where $k$ is the minimum number of positive-prize customers served by an optimal walk.
\end{theorem}

The ratio is $O(\ph(n))$ in general and $O(\ph(\OPT))$ for unit prizes, since then $k=\OPT$. 

Our lower bound holds even when any two windows are disjoint or nested (\emph{laminar}) and distances are symmetric and satisfy $d(x,z)\le\max\{d(x,y),d(y,z)\}$ (an \emph{ultrametric}). Write $\SUB=\bigcap_{\gamma>0}\mathsf{DTIME}(2^{\mathcal L^\gamma})$, where $\mathcal L$ is the input bit length.

\begin{theorem}\label{th:gap}
Even with unit prizes, a common start and end, and one window per site, OTW on ultrametrics with laminar windows admits no polynomial-time constant-factor approximation unless $\mathsf P=\NP$. If $\NP\not\subseteq\SUB$, it admits neither an $o(\ph(n))$-approximation nor an $o(\ph(\OPT))$-approximation in polynomial time.
\end{theorem}

Under $\NP\not\subseteq\SUB$, Theorems~\ref{th:main} and~\ref{th:gap} thus match up to constants in both $n$ and $\OPT$ for unit prizes. Table~\ref{tab:approximation} compares our algorithms with the earlier bounds.

\begin{table}[!t]
\centering
\caption{Polynomial-time approximation ratios for unit prizes on directed graphs. The first four problems have prescribed endpoints; the last two have a prescribed start and a free endpoint.}\label{tab:approximation}
\small
\begin{tabular}{lll}
\toprule
Problem & Earlier work & This work\\
\midrule
$k$-Tour & $O(\min\{\log n,\log^3 k\})$ & \multirow{4}{*}{$O(1)$}\\
$k$-Stroll & $O(\min\{\log n\log k,\log^4 k\})$ & \\
Minimum excess & $O(\min\{\log n\log k,\log^4 k\})$ & \\
Point-to-point orienteering & $O(\min\{\log n,\log^2\OPT\})$ & \\
\midrule
Deadline TSP & $O(\min\{\log^2 n,\log^3\OPT\})$ & \multirow{2}{*}{$O\bigl(\sqrt{\log\OPT/\log\log\OPT}\bigr)$}\\
Single-window OTW & $O(\min\{\log^3 n,\log^4\OPT\})$ & \\
\bottomrule
\end{tabular}

\end{table}

\subsection{Proof overview}\label{sec:overview}

A walk earning even $99\%$ of the optimal prize can fall short of the quota, and repeating the walk earns nothing more. We therefore preserve the full prize and allow extra length.

\begin{theorem}[Enlarging the budget]\label{th:budget}
For some absolute integer $\alpha\ge1$, a deterministic polynomial-time algorithm, given $s,t$ and $B\ge d(s,t)$ in a directed metric, finds an $s$--$t$ walk $P$ with
\[
d(P)\le \alpha B,\qquad w(P)\ge F_{s,t}(B).
\]
\end{theorem}

\begin{figure}[ht]
\centering
\begin{tikzpicture}[x=1cm,y=1cm,>=stealth,font=\sffamily\small,
 core/.style={draw=sea,fill=sea!4,rounded corners=2pt,align=center,minimum height=.74cm,inner xsep=5pt},
 output/.style={draw=slate,fill=ink!3,rounded corners=2pt,align=center,minimum height=.68cm,inner xsep=5pt}]
 \node[core] (cover) at (0,0) {List of tours\\{\footnotesize Lem.~\ref{lem:cover}}};
 \node[core] (tour) at (3.95,0) {Budget guarantee\\for tours};
 \node[core] (walk) at (8.6,0) {Budget guarantee\\for strolls};
 \node[output] (qs) at (12.95,0) {Quota stroll};
 \node[output] (qt) at (3.95,-1.28) {Quota tour};
 \node[output] (me) at (12.95,-1.28) {Minimum excess};
 \node[output] (ori) at (8.6,-1.28) {Orienteering};
 \draw[->,sea,thick] (cover)--node[above=10pt,font=\scriptsize]{\S\ref{sec:tour}, Lem.~\ref{lem:tour-from-list}}(tour);
 \draw[->,sea,thick] (tour)--node[above=10pt,font=\scriptsize]{\S\ref{sec:stroll}, Lem.~\ref{lem:stroll}}(walk);
 \draw[->,slate,thick] (walk)--node[above=10pt,font=\scriptsize]{\S\ref{sec:applications}, Lem.~\ref{lem:quota-metric}}(qs);
 \draw[->,slate,thick] (tour)--node[right,font=\scriptsize]{\S\ref{sec:applications}, Lem.~\ref{lem:quota-metric}}(qt);
 \draw[->,slate,thick] (qs)--node[left,font=\scriptsize]{\S\ref{sec:applications}, Lem.~\ref{lem:excess-metric}}(me);
 \draw[->,slate,thick] (me)--node[below,font=\scriptsize]{\S\ref{sec:applications}, Lem.~\ref{lem:round-prizes}}(ori);
 \node[text=slate,font=\footnotesize] at (0,-.72) {Sections~\ref{sec:cycles}--\ref{sec:splice}};
\end{tikzpicture}
\caption{Dependencies in the proof of the constant-factor approximations.}\label{fig:dependencies}
\end{figure}
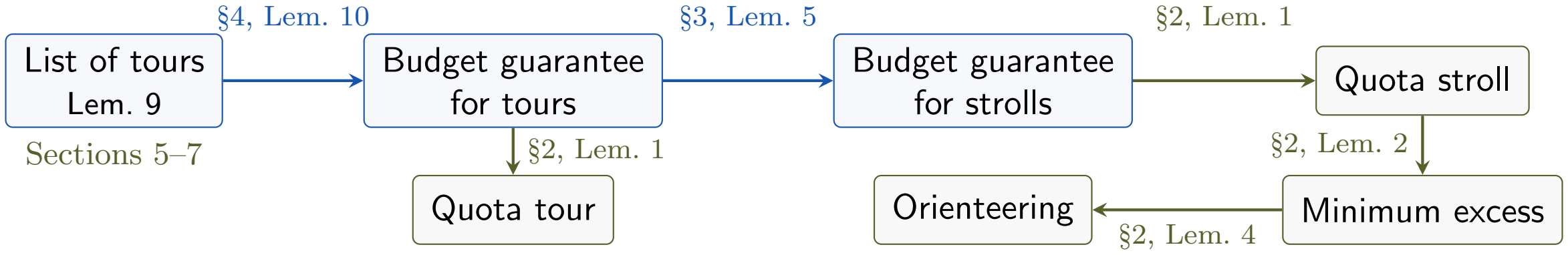

Section~\ref{sec:applications} derives Theorem~\ref{th:direct} from Theorem~\ref{th:budget}. Increasing the budget geometrically yields quota tours and strolls. Using regret distances turns quota stroll into minimum excess. The reduction of \citet[Lemma~2.5]{journal:chekuri:TALG:12} restores the strict orienteering budget for unit prizes, and rounding handles general prizes. Figure~\ref{fig:dependencies} summarizes these dependencies.

\lab{From tours to strolls}
For tours, Section~\ref{sec:tour} shows that the shortest tour on a suitable list and one additional segment suffice. Sections~\ref{sec:cycles}--\ref{sec:splice} build the list by distributing repeated visits to each site among different tours. Closing a stroll can be arbitrarily expensive. Section~\ref{sec:stroll} closes stretches separately and uses a local test to prevent double counting.

\lab{The OTW algorithm}
On each interval we apply Theorem~\ref{th:direct} to customers available throughout. The strict budget lets the next walk start on time. Sections~\ref{sec:grid}--\ref{sec:batch} use a shifted grid to show that a good set of cuts has a short description. Section~\ref{sec:price} searches for the cuts in stages. Each trial either builds a walk or lowers an upper bound on the number of customers a subproblem can contribute.

\lab{Hardness of OTW}
The proof is independent of the algorithms. Section~\ref{sec:lower} maps nested time blocks to subtrees. Coloring errors force several blocks to share locations. Section~\ref{sec:sound} uses travel times to enforce this map and translates the loss of distinct locations into a loss of prize.

\section{From the budget guarantee to constant approximations}\label{sec:applications}
We use Theorem~\ref{th:budget} to prove Theorem~\ref{th:direct}. For now the distances form a directed metric. Shortcutting keeps the initial and final positions and one occurrence of every other visited site. Thus a comparison walk needs at most $n=|V|$ arcs.

\begin{lemma}[Quota tours and strolls]\label{lem:quota-metric}
If the budget guarantee of Theorem~\ref{th:budget} holds for tours or strolls with factor $\beta\ge1$, the corresponding quota problem admits a deterministic polynomial-time $2\beta$-approximation.
\end{lemma}
\begin{proof}
Clear denominators in the lengths. Try $B=0$ and the powers of two up to the first one at least $n\max_{u,v}d(u,v)$, skipping infeasible budgets. Keep the shortest answer meeting $Q$. If the optimum is $L$, some trial has $L\le B\le 2L$, including when $L=0$. That trial meets the quota at length at most $2\beta L$. The number of trials is polynomial in the input size.
\end{proof}

\begin{lemma}[Minimum excess]\label{lem:excess-metric}
A deterministic polynomial-time $\gamma$-approximation for quota stroll in a directed metric yields a deterministic polynomial-time $\gamma$-approximation for minimum excess.
\end{lemma}
\begin{proof}
For a start $a$ use the regret distances
\begin{equation}\label{eq:regret}
d_a(u,v)=d(a,u)+d(u,v)-d(a,v).
\end{equation}
They are nonnegative, and $d_a(u,v)+d_a(v,z)-d_a(u,z)=d(u,v)+d(v,z)-d(u,z)\ge0$ shows the directed triangle inequality. They telescope along any $a$--$b$ walk $P$ to $d_a(P)=d(P)-d(a,b)$. Setting $a=s$, the quota algorithm under $d_s$ therefore approximates minimum excess, including when the optimum is zero.
\end{proof}

\lab{Orienteering}
The following reduction applies to prescribed endpoints in directed graphs.
\begin{lemma}[{\citealp[Lemma~2.5]{journal:chekuri:TALG:12}}]\label{lem:excess-orienteering}
For unit prizes, a $\gamma$-approximation for minimum excess gives a $\lceil\gamma\rceil$-approximation for orienteering with the original budget.
\end{lemma}
This gives factor $h=2\alpha$ for counting distinct vertices. We next allow general prizes.

\begin{lemma}\label{lem:round-prizes}
In a directed metric, a deterministic polynomial-time $2\alpha$-approximation for minimum excess yields a deterministic polynomial-time $4h$-approximation for ordinary orienteering with nonnegative prizes. A deterministic polynomial-time $O(\ph(\OPT))$-approximation for unit-prize OTW yields an $O(\ph(k))$-approximation for nonnegative prizes, where $k$ is the minimum number of positive-prize customers served by an optimal walk.
\end{lemma}
\begin{proof}
Remove customers that no feasible $s$--$t$ walk can serve and let $w_*$ be the largest remaining prize. If no positive prize remains, direct travel suffices. Try $k=1,\ldots,n$ and keep the best walk by original prize. Put $\Delta=w_* /(4hk)$ and replace customer $v$ by $\lfloor w_v/\Delta\rfloor$ unit customers at distinct zero-distance copies of $v$, keeping its window if present. This gives at most $4hnk$ copies, since $w_v/\Delta\le4hk$ for every remaining customer. The copies inherit the distances between their original sites. A visit serving $v$ can be extended to serve all its copies without extra travel time. For OTW, use auxiliary copies of $s$ and $t$ as the endpoints, each with a unit-prize customer whose window is $[B+1,B+1]$, so it cannot be served by time $B$.

For either problem, take an optimal walk of prize $W$ serving $k$ positive-prize customers; for OTW choose one with minimum $k$, as in Theorem~\ref{th:main}. Since $w_*\le W\le k w_*$, rounding loses at most $k\Delta=w_*/(4h)\le W/(4h)$, and the optimum number $m$ of copies satisfies
\[
\Delta m\ge W-k\Delta\ge W/2,\qquad
4hk\le m\le W/\Delta\le 4hk^2.
\]
A customer of prize $w_*$ has $\lfloor w_*/\Delta\rfloor=4hk$ copies, which gives the lower bound. Any walk serving $g$ copies earns at least $\Delta g$ in original prizes.

For ordinary orienteering keep only the copy vertices and two extra vertices for the terminals, even when $s=t$. They inherit their sites' distances, including zero between copies. An optimal walk lifts to a walk visiting at least $m$ vertices. The cited lemma therefore gives at least $m/h-2\ge m/(2h)$ customer copies after excluding the terminals, since $m\ge4hk\ge4h$. These earn at least $\Delta m/(2h)\ge W/(4h)$ in original prizes. Thus we can take $\rho=4h$ as our approximation factor. With windows it suffices to solve the unit case, since $\ph(m)=O(\ph(k))$.
\end{proof}

\begin{proof}[Proof of Theorem~\ref{th:direct}]
Lemmas~\ref{lem:quota-metric}, \ref{lem:excess-metric} and~\ref{lem:round-prizes} give the stated approximations on directed metrics.

To extend these guarantees to directed graphs, let $M\ge1$ bound all finite distances. Add missing arcs longer than $(2\alpha+1)nM$ and, when a budget $B$ is given, longer than $B$ before taking the metric closure. A feasible quota has a witness of length at most $nM$, so the quota algorithms return a walk of length at most $2\alpha nM$, which uses no added arc. For excess, the returned walk has length at most $2\alpha nM+d(s,t)\le(2\alpha+1)nM$ and therefore uses no added arc. For orienteering, the returned walk has length at most $B$, so it also uses no added arc. Expand the answer and check feasibility. For the quota problems, report infeasibility if the check fails or no answer meets the quota. For orienteering, reject $d(s,t)>B$ and keep direct travel as a fallback.
\end{proof}

\section{Reducing strolls to tours}\label{sec:stroll}
Suppose we can already enlarge the budget by a factor $\beta$ when the two endpoints agree. How can we move the destination away from the root? Closing an entire stroll can be arbitrarily expensive. We will close short stretches separately and travel only forward between them.

\begin{lemma}\label{lem:stroll}
If Theorem~\ref{th:budget} holds for tours with factor $\beta\ge1$, then it holds for strolls with factor $120\beta$.
\end{lemma}

The proof has two parts. In Section~\ref{sec:close-stretches}, we first divide an optimal stroll into stretches that can be closed cheaply. Sections~\ref{sec:markers}--\ref{sec:dp} then construct a stroll without knowing the optimum, using a local test to count prizes safely.

\subsection{Which stretches can be closed?}\label{sec:close-stretches}
Assume $s\ne t$. At budget zero, contract the strongly connected components of the zero-length arcs. A walk can collect every prize in a component before leaving it. A maximum-prize path in the resulting acyclic graph from the component of $s$ to that of $t$ solves this case exactly.

For $B>0$ give each arc between different sites the integer length
\[
D(u,v)=1+\left\lfloor nd(u,v)/B\right\rfloor,\qquad D(u,u)=0.
\]
This is a directed metric since $\lfloor x+y\rfloor\le\lfloor x\rfloor+\lfloor y\rfloor+1$. Fix a simple optimal stroll $P$ under the original budget, called the \emph{comparison stroll}. Since $P$ has at most $n$ arcs and $d(P)\le B$, we have $D(P)\le n+(n/B)d(P)\le2n$. For any walk $W$ we have $d(W)\le BD(W)/n$. All remaining distances in this section use $D$.

Call an interval of $P$ \emph{reversible} if the distance from its last site back to its first is at most $18$ times its forward length. The factor 18 will be used in Lemma~\ref{lem:nine}. An arc in no reversible interval is a \emph{separator}. The maximal subwalks of $P$ remaining after removing the separators are its \emph{stretches}. A stretch may consist of a single site. Every arc of a stretch belongs to a reversible interval within it.
\begin{figure}[ht]
\centering
\begin{tikzpicture}[x=1cm,y=.89cm,font=\small]
 \draw[very thick,ink,->] (0,0)--(13,0);
 \draw[very thick,rust,->] (9,0)--(10.5,0);
 \foreach \x in {0,1.5,3,4.5,6,7.5,9,10.5,12}{
      \fill[ink] (\x,0) circle (1.55pt);
 }
 \draw[thick,sea,->] (4.5,.12) to[bend right=27] (0,.12);
 \draw[thick,sea,->] (7.5,.12) to[bend right=27] (3,.12);
 \draw[thick,sea,->] (9,.12) to[bend right=27] (6,.12);
 \draw[thick,slate,->] (3,-.32)--(4.5,-.32);
 \draw[thick,slate,->] (6,-.32)--(7.5,-.32);
 \node[below] at (0,-.08) {$a$};
 \node[below] at (9,-.08) {$b$};
 \node[above,sea] at (4.5,.83) {return connections};
 \node[below,slate] at (5.2,-.47) {forward overlaps};
 \node[above,rust] at (9.75,.25) {separator};
 \node[below] at (11.45,-.1) {next stretch};
\end{tikzpicture}
\caption{The backward connections close one stretch. Every original arc pays for at most two selected intervals. The separator is traversed only in the forward direction.}\label{fig:close}
\end{figure}
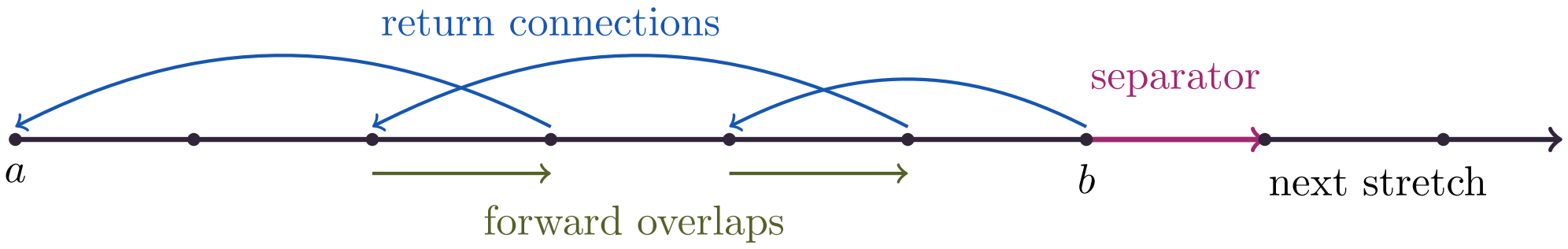

\begin{lemma}\label{lem:close}
A stretch of length $F$ admits a tour from its first site visiting all its sites, using only those sites, of length at most $38F$.
\end{lemma}
\begin{proof}
For a singleton stay put. Otherwise take an inclusion-minimal cover of the arcs by reversible intervals. No arc belongs to three selected intervals. Among three sharing an arc, one starting first and one ending last cover the third. Thus the forward lengths sum to at most $2F$. Close each interval by its return arc, at a cost of at most $(1+18)$ times its forward length. Consecutive intervals in the cover share a site, so we can splice the resulting tours at shared sites. The total length is at most $19\cdot 2F$.
\end{proof}

The separators depend on the unknown comparison stroll. The algorithm will try all possible separator arcs as boundaries of subproblems. The danger is that tours chosen for different stretches might collect the same prize. We next give a test that prevents this even for guesses unrelated to $P$.

\subsection{A local rule for counting prizes}\label{sec:markers}
To represent candidate separators as distinct boundaries, for each ordered pair $(x,y)$ of distinct sites add a private point $p$, called a \emph{marker}, with only the indicated entrance and exit. We keep the original arc.
\[
x_p=x \ \xrightarrow{\quad e_p=D(x,y)\quad}\ p\
\xrightarrow{\quad 0\quad}\ y_p=y.
\]
Add two end markers $L,R$ with only $L\to s$ of length zero and $t\to R$ of length one. Set $y_L=s$, $x_R=t$ and $e_R=1$. Use $D$ also for shortest distances in this graph, allowing infinity. Distances between original sites are unchanged.

\begin{figure}[ht]
\centering
\begin{tikzpicture}[x=1cm,y=1cm,>=stealth,font=\small]
 \draw[->,thick,rust] (0,0)--node[above] {$e_p$} (1.9,0);
 \draw[->,thick,sea] (2.1,0)--node[above] {$0$} (3.9,0);
 \draw[->,very thick,sea] (4,0)--node[above] {stretch of length $F$} (9.45,0);
 \draw[->,thick,sea] (9.5,0)--node[above] {$e_q$} (11.4,0);
 \draw[->,thick,rust] (11.6,0)--node[above] {$0$} (13.45,0);
 \foreach \x/\z in {0/x_p,4/y_p,9.5/x_q,13.5/y_q}{
    \fill[ink] (\x,0) circle (1.55pt);
    \node[below] at (\x,-.03) {$\z$};
 }
 \foreach \x/\z in {2/p,11.5/q}{
    \draw[draw=sea,fill=white,thick] (\x,0) circle (2.25pt);
    \node[above,sea] at (\x,.04) {$\z$};
 }
 \draw[sea] (2,-.18)--(2,-.67)--(11.5,-.67)--(11.5,-.18);
 \node[below,sea] at (6.75,-.67) {one gap of width $F+e_q$};
\end{tikzpicture}
\caption{Open circles denote private markers. The gap pays for the separator on its right. It can earn prize at $x_q$, whereas $y_q$ belongs to the next stretch.}\label{fig:marker}
\end{figure}
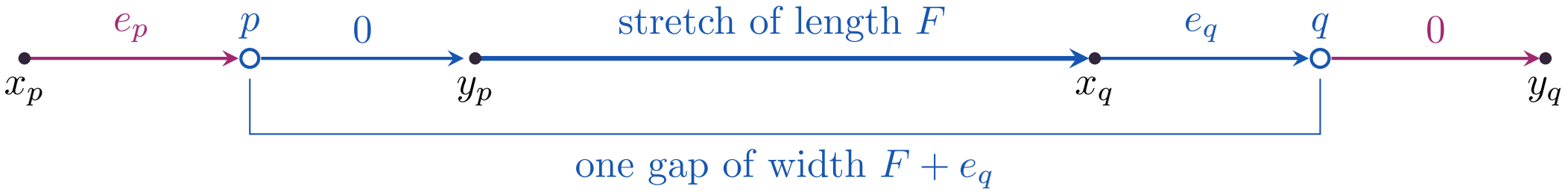

On $P$ use just the markers for its separators, with $L,R$ at the ends. A \emph{gap} from a marker $p$ to the next marker $q$ consists of the exit to $y_p$, the stretch from $y_p$ to $x_q$, and the entrance into $q$. Its \emph{width} is $h=F+e_q$, where $F$ is the length of the stretch. Figure~\ref{fig:marker} illustrates the convention. The widths are positive integers and sum to $D(P)+1$, which is at most $H=2n+1$.

\lab{Eligible sites}
For any pair of markers $p,q$, allow a gap with these boundaries to collect prizes only in
\begin{equation}\label{eq:eligible}
U(p,q)=\{v\in V: D(v,p)>18D(p,v),\ D(q,v)>18D(v,q)\}.
\end{equation}
Here $V$ contains only original sites. All sites $v$ of the comparison stretch pass the tests. For example, if $p$ is internal, the interval from $x_p$ to $v$ crosses the separator at $p$. Thus $D(v,p)=D(v,x_p)+e_p>18D(p,v)$. Similarly, the interval from $v$ to $y_q$ gives $D(q,v)=D(y_q,v)>18(D(v,x_q)+e_q)=18D(v,q)$ for internal $q$. At the ends, $D(v,L)=D(R,v)=\infty$, so the corresponding tests hold automatically.

\lab{A test on an interval of gaps}
Let $p_i$ and $p_j$ be markers in that order on $P$, and $W$ the sum of the intervening gap widths. Then
\begin{equation}\label{eq:back}
D(p_j,p_i)>18W.
\end{equation}
For internal markers use the interval from $x_{p_i}$ to $y_{p_j}$, which crosses a separator and has length $W+e_{p_i}\ge W$. Its return costs at most $D(p_j,p_i)$. End markers again give infinity.

\begin{lemma}\label{lem:duplicate}
Consider any sequence of gaps with $D(p,q)\le h$ on every gap of width $h$. If two gaps share an eligible site, write $p_i$ for the end of the first gap, $p_j$ for the start of the second and $W$ for the width between these positions. Then $W>0$ and $D(p_j,p_i)<W$.
\end{lemma}
\begin{proof}
For a shared site $v$ put $a=D(v,p_i)$ and $b=D(p_j,v)$. By~\eqref{eq:eligible} and the forward bound,
\[
18a<D(p_i,v)\le W+b,\qquad
18b<D(v,p_j)\le a+W.
\]
Thus $17(a+b)<2W$, so $W>0$ and $D(p_j,p_i)\le a+b<W$.
\end{proof}

Testing~\eqref{eq:back} on every pair would eliminate all duplicates. We show that one test per subproblem suffices.

\subsection{One return test per subproblem}\label{sec:median}
To organize the dynamic program, build a tree on an ordered list of gaps. A single gap is a leaf. Otherwise choose the gap containing the midpoint in total width, breaking ties either way. The children are the left remainder, the middle gap as a leaf and the right remainder. Omit empty remainders. Each remainder has at most half the parent's width. We test~\eqref{eq:back} only between the two ends of each node, including leaves.

\begin{figure}[ht]
\centering
\begin{tikzpicture}[x=1cm,y=1cm,font=\small]
 \draw[slate,thin] (0,0)--(13,0);
 \draw[sea,very thick,->] (0,0)--(2.75,0);
 \draw[sea,very thick,->] (10.25,0)--(13,0);
 \draw[rust,very thick,->] (10.25,.08) to[bend right=19] (2.75,.08);
 \draw[ink,thick,->] (13,-.07) to[bend left=12] (0,-.07);
 \foreach \x/\k in {0/i,2.75/l,10.25/r,13/j}{
    \fill[ink] (\x,0) circle (1.6pt);
    \node[above,fill=white,inner sep=1pt] at (\x,.13) {$p_{\k}$};
 }
 \node[above,rust] at (6.5,.76) {tested return of cost greater than $18w$};
 \node[below] at (6.5,-.81) {return to be bounded};
 \node[above,sea,font=\footnotesize] at (1.38,.05) {forward};
 \node[above,sea,font=\footnotesize] at (11.65,.05) {forward};
\end{tikzpicture}
\caption{The outer return and the two forward portions would realize the tested return. The forward portions cost at most $W-w$, regardless of the actual cost of tours collecting prizes.}\label{fig:witness}
\end{figure}
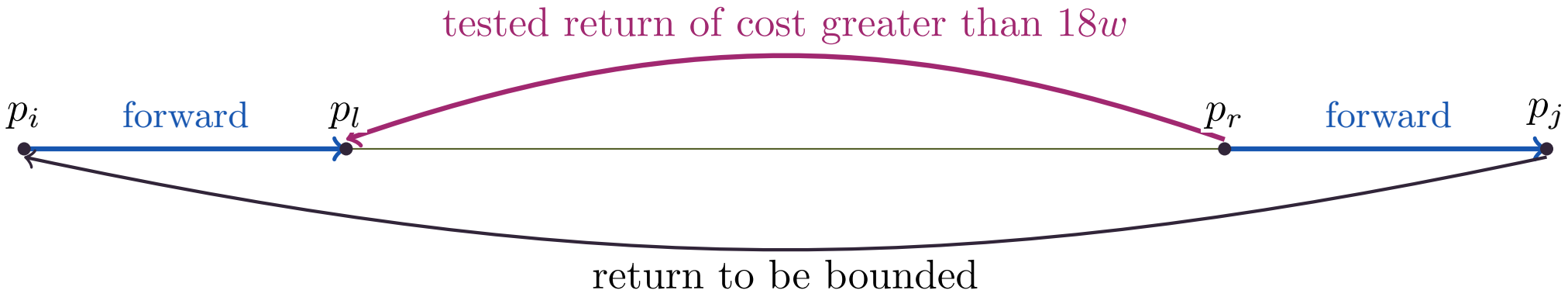

\begin{lemma}\label{lem:nine}
Every nonempty interval of whole gaps of width $W$ contains a complete node of width at least $W/9$. Consequently, if all node tests pass and each gap satisfies its forward bound, the eligible sets of all gaps are pairwise disjoint.
\end{lemma}
\begin{proof}
First consider a prefix. It contains a node of at least a quarter of its width. Indeed, descend as long as the prefix lies in the left remainder. At a leaf we are done. Otherwise the prefix contains the whole left remainder and the middle gap, together at least half the current node. The larger of these gives the claim. The same argument holds for a suffix.

Take the smallest node enclosing the interval. Unless it is a leaf, the interval consists of a suffix of the left remainder, the middle gap and a prefix of the right remainder. If $w$ is the largest width of a node contained in the interval, then $W\le 4w+w+4w$.

A shared eligible site would give a return of length less than $W$ across a nonempty interval from $p_i$ to $p_j$ by Lemma~\ref{lem:duplicate}. Use this return and the two forward portions in Figure~\ref{fig:witness} to return across the contained node of width $w$. The cost is at most $D(p_j,p_i)+W-w<2W-w<2W\le18w$, contradicting its test.
\end{proof}

For example, on gaps of widths $2,1,7,1,2$, the first split leaves two subproblems of width three. The gap of width seven is a leaf, even though it alone occupies more than half the total width.

The width used in these tests describes the original forward trip. The tours we will insert may be much longer. The proof needs only the direct distances between consecutive markers, which do not change when we replace a stretch by a tour.

\subsection{The dynamic program}\label{sec:dp}
Store the maximum prize $T(p,q,h)$ among the trees constructed by the program between markers $p,q$ of total width $1\le h\le H$. Require~\eqref{eq:back} with $W=h$ in every entry. Allow $L$ only on the left and $R$ only on the right. Interior markers always represent original arcs. Treat impossible entries as having value $-\infty$.

\lab{Single gap}
Put $a=y_p$, $b=x_q$, $F=h-e_q$. Require $a,b\in U(p,q)$ and $D(a,b)\le F$. In particular $D(p,q)\le D(a,b)+e_q\le F+e_q=h$. On the metric restricted to $U(p,q)$, call the tour algorithm from $a$ with budget $38F$. Go from $p$ to $a$, take the tour, then go directly to $b$ and on to $q$. The exit from $q$ is left for the next gap. Store the distinct prize of original sites on this walk as $\operatorname{leaf}(p,q,h)$.
\lab{Combining entries}
For a nonleaf try a middle gap $(u,v)$ of width $c$ and left and right widths $\ell,r$ with $\ell+c+r=h$, $c\ge 1$ and $0\le \ell,r\le h/2$. At least one remainder is nonempty. The middle gap must itself pass the leaf tests. Take the best of the leaf value and all sums
\[
T(p,u,\ell)+\operatorname{leaf}(u,v,c)+T(v,q,r).
\]
An empty remainder contributes zero and requires its endpoints to agree. All nonempty remainders have smaller width, so we can fill the table in increasing order of $h$.

\begin{proof}[Proof of Lemma~\ref{lem:stroll}]
The comparison gaps admit this decomposition and pass all its tests. At each comparison gap Lemma~\ref{lem:close} supplies a feasible tour in the restricted metric of the leaf call. Hence the leaf earns at least the comparison prize there. Summing over the tree shows that $\max_{h\le H}T(L,R,h)$ is at least $F_{s,t}(B)$.

Conversely every tree assembled by the program passes the node tests. Lemma~\ref{lem:nine} makes every sum exact. In particular replacing a child by a better entry with the same boundaries and width is safe, whatever the choices elsewhere in the tree.

A leaf costs at most $38\beta F+D(a,b)+e_q\le40\beta h$. Concatenate the chosen leaves, replace each internal marker by its original arc, and delete the two end markers. The resulting stroll has original length at most
\[
\frac{B}{n}\,40\beta H\le 120\beta B.
\]
There are $O(n^2)$ markers and $O(n)$ widths. Each transition guesses a constant number of these, and there is at most one tour call per leaf entry. This proves the lemma.
\end{proof}

\section{The budget guarantee for rooted tours}\label{sec:tour}
We now prove the rooted case needed in Lemma~\ref{lem:stroll}. From here on the root is $r$, and we use $c$ for the directed metric. We may set $w_r=0$ for the analysis. Discard every site $v$ with $c(r,v)+c(v,r)>B$. This preserves all tours of length at most $B$ and gives $c(u,v)\le c(u,r)+c(r,v)\le2B$ for all remaining sites $u,v$. Write $V$ for the remaining sites including $r$ and $M=V\setminus\{r\}$.

\subsection{Fractional visits}
For each nonroot site $i$ let $y_i$ represent the fraction of its prize we plan to collect. A circulation $x$ assigns nonnegative values to arcs so that the total entering each site equals the total leaving it. Its cost accounts for travel. We require $y_i$ units of capacity across every cut separating $i$ from the root. We solve the following LP.
\begin{equation}\label{eq:circulation}
\begin{aligned}
\max\quad &\sum_{i\in M}w_i y_i\\
\text{subject to}\quad & x\ge0,\quad c(x)\le B,\quad 0\le y_i\le1 &&(i\in M),\\
& x(\delta^-v)=x(\delta^+v)\le1 &&(v\in V),\\
& x(\delta^-U)\ge y_i &&(i\in U\subseteq M).
\end{aligned}
\end{equation}

Here $x$ is a circulation, $c(x)=\sum_e c_e x_e$ and $\delta^-U,\delta^+U$ are the entering and leaving arcs. We omit braces for singletons and use no loops. The cut constraints have a polynomial formulation using a separate flow of value $y_i$ from $r$ to each $i$, each with capacities $x$. Shortcutting a feasible tour to one occurrence per nonroot site gives a simple cycle, or the stationary tour. Its arc vector and visit indicators are feasible. Thus the optimal objective $Y$ is at least the best nonroot prize at budget $B$.
\subsection{Averaging over a list of tours}
The LP can give each of a hundred sites a small fraction of a visit. A tour that enters just one of them a hundred times would be of little use. We will spread visits over a list of tours. The factor of two in the following coverage guarantee compensates for splitting the list into at most twice as many segments.

\begin{lemma}[Tour coverage]\label{lem:cover}
From a solution $(x,y)$ of~\eqref{eq:circulation} we can construct in deterministic polynomial time a nonempty list of rooted tours of average length at most $KB$, for an absolute constant $K$. For every $v\in M$ the fraction of tours visiting $v$ is at least
\[
\min\{1,2y_v\}.
\]
Each tour counts at most once at $v$. Identical tours may occupy different positions on the list.
\end{lemma}

\begin{lemma}[A tour from a list]\label{lem:tour-from-list}
Given an optimal solution to~\eqref{eq:circulation} and a list satisfying Lemma~\ref{lem:cover}, one can construct in deterministic polynomial time a rooted tour of length at most $(2K+2)B$ and prize at least $Y$.
\end{lemma}
\begin{proof}
Let $m$ be the number of tours and $L$ their average length. Take a shortest tour on the list. It costs at most $L$ and visits the set $H=\{v\in M:y_v\ge1/2\}$, since $\min\{1,2y_v\}=1$ for every $v\in H$. We will add a single segment to collect enough prize outside $H$.

On each listed tour mark the first visits to sites outside $H\cup\{r\}$. If $L=0$, use the original zero-length tours as segments. Otherwise, group these marks by the integer part of the distance traveled from the start divided by $L$. Each nonempty group gives a segment from its first mark to its last. In this case, a tour $P$ gives at most $1+c(P)/L$ segments, each of length at most $L$. For $L>0$, summing over the list gives at most $m+\sum_P c(P)/L=2m$ segments; for $L=0$, there are at most $m$.

Count only the marks. By Lemma~\ref{lem:cover}, their total prize is at least
\[
2m\sum_{v\in M\setminus H} w_v y_v.
\]
If there is a mark, the best segment therefore earns at least $\sum_{v\in M\setminus H}w_vy_v$. If the segment starts at $u$ and ends at $v$, enter and leave it from and to $r$ at cost $c(r,u)+c(v,r)\le2B$ by the initial filtering. If there are no marks, use the stationary tour at $r$ in place of the segment. Splicing the resulting walk into the shortest tour at $r$ gives
\[
\text{length}\le 2L+2B,\qquad
\text{prize}\ge w(H)+\sum_{v\in M\setminus H}w_vy_v\ge Y.
\]
Since $L\le KB$, this proves the claim.
\end{proof}

\lab{An example}
Suppose three sites have visit values $3/4,1/4,1/8$. In a list of eight tours they appear on at least eight, four and two tours, respectively. The shortest tour already covers the first site. The remaining marks are spread across at most sixteen segments. Their average prize is at least one quarter of the second prize plus one eighth of the third.

\lab{Proof plan}
To build the list, give each site a demand $D_v$ for the number of tours that should visit it. We will use powers of two, so whenever one demand exceeds another it is at least twice as large. The construction has three steps, each with the same target.
\begin{center}
\small
\begin{tabular}{cll}
\toprule
Section & Object & Guarantee for a nonroot site $v$\\
\midrule
\ref{sec:cycles} & Integer circulation & At least $D_v$ entrances\\
\ref{sec:offers} & Closed walks from earlier sites & At least $D_v$ separate walks through $v$\\
\ref{sec:splice} & List of tours from $r$ & At least $D_v$ tours through $v$\\
\bottomrule
\end{tabular}
\end{center}
\section{Tour coverage: from circulations to cycle forests}\label{sec:cycles}
We begin the proof of Lemma~\ref{lem:cover}. Suppose we want $D_v$ of our tours to visit $v$. One way to make a visit is to take a short closed walk through $v$ from a site $u$ that many tours already visit. The next two sections build a supply of such walks. We use the same integer $D_v$ throughout the construction.

\subsection{Integer demands}
Write $n=|V|$ after the initial filtering. Let $R$ be the smallest power of two at least $n^2$. We will have $R$ tours. Give the root demand $D_r=R$ and for $v\ne r$ choose the smallest power of two satisfying
\[
D_v\ \ge\ \max\{n,\,R\min\{1,2y_v\}\}.
\]
Thus $n\le D_v\le R$. The factor two pays for cutting long tours into segments in Section~\ref{sec:tour}. The lower bound of $n$ visits lets us use a greedy rule in Section~\ref{sec:splice}.

\lab{Buying enough entrances}
Round each $4Rx_e$ up to an integer. Restore balance by sending arcs from sites short of outgoing arcs to sites short of incoming arcs. Rounding adds at most $n^2$ arcs and creates at most that much positive imbalance. Finally add $2n$ copies of the round trip $r,v,r$ for each $v\ne r$.

Let $C$ be the total cost. An arc costs at most $2B$ and each added round trip costs at most $B$. By~\eqref{eq:circulation}, for $v\in U\subseteq M$,
\[
\begin{aligned}
C &\le 4R c(x)+4n^2 B+2n^2 B\le 10RB,\\
|\delta^- U|&\ge 4Ry_v+2n\ge D_v.
\end{aligned}
\]
Indeed, $D_v\le2\max\{n,R\min\{1,2y_v\}\}\le2n+4Ry_v$. The added round trips cost only $O(RB)$ in total since $R\ge n^2$. They give us the $n$ visits needed for the greedy rule even when $y_v=0$. The degree bounds in the LP give $\sum_e x_e\le n$, so the number of arcs is $O(Rn+n^2)$ and hence polynomial.

\subsection{Eliminating sites}\label{sec:split}
Put $r$ first and order the other sites by nonincreasing demand, breaking ties arbitrarily. Write $u\prec v$ if $u$ is earlier than $v$. We will construct walks that visit $v$ from earlier sites.

A \emph{split} at $z$ replaces $u\to z\to v$ by $u\to v$, dropping any resulting loop. It preserves balance. We use the following splitting theorem.

\begin{lemma}[{\citealp[Theorem~14.1.4]{book:bangjensen:BOOK:09}}]
In an Eulerian directed multigraph, for any arc entering $z$ there is a departing arc with which it can be split while preserving all pairwise minimum cut values among vertices other than $z$.
\end{lemma}

Eliminate the nonroot sites from last to first, splitting at each until it is isolated. Apply the theorem in the weak component containing the chosen arc, which is Eulerian by balance. Find a partner by trying all choices and checking minimum cuts. Just before eliminating $v$, the surviving cut requirement from $r$ gives $|\delta^-v|\ge D_v$. Record every split, including those that produce a loop.

We now undo the splits. When $v$ returns, all other sites present are earlier than $v$. The restoration partitions the arcs into simple cycles and records how the cycles meet. We use this information to separate repeated visits in Section~\ref{sec:offers}.
\subsection{Restoring simple cycles}\label{sec:forest}
\begin{figure}[ht]
\centering
\begin{tikzpicture}[x=1cm,y=1cm,font=\small,
 block/.style={draw=ink,rounded corners=2pt,fill=ink!5,minimum width=1.58cm,minimum height=.72cm},
 hub/.style={circle,draw=sea,fill=sea!8,text=ink,minimum size=.63cm,inner sep=1pt},
 tok/.style={draw=rust,fill=rust!5,minimum size=.52cm,inner sep=1pt}]
 \draw[sea,very thick] (-1.48,0)--(11.8,0);
 \draw[slate,dashed,thick] (0,0)--(0,1.13);
 \node[block] at (0,0) {$(4,3,0)$};
 \node[hub] at (1.7,0) {$4$};
 \node[block] at (3.45,0) {$(4,2)$};
 \node[hub] at (5.2,0) {$2$};
 \node[block] at (6.95,0) {$(4,2)$};
 \node[hub] at (8.7,0) {$4$};
 \node[block] at (10.45,0) {$(4,1)$};
 \node[tok] at (-1.48,0) {$0$};\node[tok] at (0,1.13) {$3$};
 \node[tok] at (11.8,0) {$1$};
 \node[anchor=west,text=slate] at (1.3,1.1) {We will root the tree at the leftmost block.};
 \node[text=slate,font=\footnotesize] at (0,-.76) {$0\to4\to3\to0$};
 \node[text=slate,font=\footnotesize] at (3.45,-.76) {$4\leftrightarrow 2$};
 \node[text=slate,font=\footnotesize] at (6.95,-.76) {$2\leftrightarrow 4$};
 \node[text=slate,font=\footnotesize] at (10.45,-.76) {$4\leftrightarrow 1$};
\end{tikzpicture}

\caption{Circles and squares are labelled nodes. The two nodes labelled $4$ are separated by $2$. Below each block are the arcs of its directed cycle.}\label{fig:forest}
\end{figure}
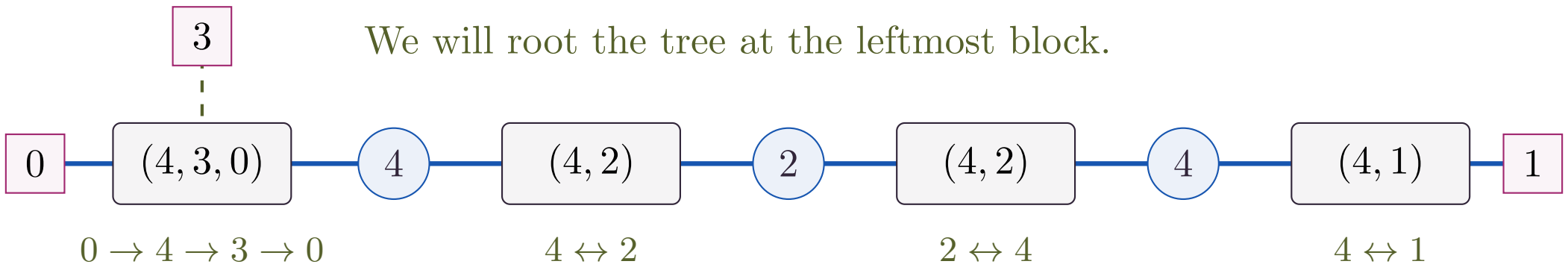

Call a simple directed cycle a \emph{block}. We record the blocks in a forest with two kinds of nodes. Each block has one neighbor for every site on it, labelled by that site. A node labelled $v$ of degree $a$ represents $a$ visits to $v$, one per incident block. Different nodes can have the same label. Figure~\ref{fig:forest} gives an example.

\begin{lemma}\label{lem:forest}
We can partition the arcs of the integer circulation into blocks, of total cost $C$, with the following properties in the forest.
\begin{enumerate}
\item Each nonroot site $v$ has at least $D_v$ visits in trees containing an earlier label.
\item At a nonleaf node labelled $v$, every branch contains an earlier label. A branch is a component left after deleting the node.
\item The path between two different nodes labelled $v$ in one tree contains an earlier label.
\end{enumerate}
\end{lemma}
\begin{proof}
Start with the empty forest. On restoring $z$, a discarded loop from $u\to z\to u$ gives a new tree with one block $(u,z)$ and two labelled leaves.

For each old block containing $j\ge1$ shortcuts of this step, expand all of them through $z$. Cut the cycle at its $j$ occurrences of $z$. The resulting $j$ simple cycles each contain an old site. Each old site occurs in exactly one of them, since the old block was a simple cycle. Replace the old block by these $j$ blocks joined to a single new node labelled $z$. Reattach each old neighbor to the block containing its occurrence.

Replacing a node by a star preserves the tree and all old labelled degrees. Every restored entrance at $z$ gives one incidence in a tree containing an old label. This gives (1). Each branch at a new nonleaf contains an old label. Two new nodes labelled $z$ in the same tree came from different blocks, so their path also contains an old label. Old labels precede $z$, and the witnesses to (2) and (3) for old nodes persist. This proves the induction.
\end{proof}

\lab{A running example}
Use numerical order. Start with $(0,1)$. Expanding both arcs through $2$ gives $(0,2)$ and $(2,1)$ joined at $2$. Insert $3$ on $2\to0$, then insert $4$ on both arcs incident to $2$ in each block. The two resulting blocks at $2$ have $2$ as their earliest site. To reach $2$ from an earlier site we have to use a neighboring block.

Site $2$ has one node of degree two. Site $4$ has two nodes of degree two. We must supply two visits to $2$ and four to $4$, each from an earlier site.

To see why both properties matter, walk around the tree. An excursion exploring a whole branch from a node labelled $4$ sees an earlier site by property~(2). Going from one node labelled $4$ to the other forces us through $2$, as in property~(3).
\section{Tour coverage: from cycle forests to detours}\label{sec:offers}
A \emph{detour} is a closed walk with a specified origin. It supplies one visit to each later site on the walk, regardless of repetitions. Identical walks count separately if we pay for each copy.

\begin{lemma}\label{lem:offers}
In deterministic polynomial time we can construct detours of total cost at most $5C$ supplying every nonroot site $v$ at least $D_v$ times.
\end{lemma}

\begin{proof}[Proof of Lemma~\ref{lem:offers}]
Imagine walking around each tree of Lemma~\ref{lem:forest}, traversing each edge once in each direction. Every time we go through a block we could pay for a copy of its cycle. The cost would be too high at blocks of large degree. We first reduce the degree of every block to at most three. We spend at most $2C$ to reach the minimum labels of the detached subtrees and at most $3C$ to supply all other required visits.

\subsection{Keeping two children at each block}
Root each tree at any block. We use the order $\prec$ of Section~\ref{sec:split}. Each subtree has a unique node of minimum label, since the path between two copies of a label contains an earlier label by property~(3). At a block $B$, order the children $u_1,\ldots,u_\ell$ by the minimum labels of their subtrees,
\[
b_1\prec b_2\prec\cdots\prec b_\ell.
\]
These minima are distinct because the path between two child subtrees passes through $B$ and no other nodes outside them. We use $b_i$ for both the label and its unique node in that subtree. Every such minimum is a leaf of the original tree. A nonleaf would have an earlier label in each child branch by property~(2).

Keep the edges to the first two children, or to the only child if $\ell=1$. Cut the edges to all other children. Do this at every block as in Figure~\ref{fig:prune}. Every subtree still has a path from its top node to its minimum, since such a path always takes the first child at a block.
\begin{figure}[ht]
\centering
\begin{tikzpicture}[x=1cm,y=1cm,font=\small,
 point/.style={draw=slate,fill=white,circle,minimum size=.59cm,inner sep=0pt},
 blocknode/.style={draw=ink,fill=ink!5,rounded corners=1.5pt,minimum width=.78cm,minimum height=.53cm}]
 \node[blocknode] (B) at (4,0) {$B$};
 \draw[ink,thick] (4,.26)--(4,.78);
 \node[anchor=west,slate] at (4,.64) {parent};
 \foreach \i/\xx in {1/0,2/2.6,3/5.4,4/8} {
    \node[point] (u\i) at (\xx,-1.05) {$u_{\i}$};
    \node[point] (b\i) at (\xx,-2.48) {$b_{\i}$};
 }
 \foreach \i in {1,2}{\draw[ink,thick] (B)--(u\i);}
 \foreach \i in {3,4}{\draw[rust,very thick,dashed] (B)--(u\i);}
 \draw[slate,densely dotted,thick] (u1)--(b1);
 \foreach \i in {2,3,4} {
    \draw[sea,very thick] (u\i)--(b\i);
 }
 \draw[ink,thick] (9.15,-.32)--(10.15,-.32);
 \node[anchor=west] at (10.3,-.32) {Keep};
 \draw[rust,very thick,dashed] (9.15,-1.24)--(10.15,-1.24);
 \node[anchor=west] at (10.3,-1.24) {Detach};
 \draw[sea,very thick] (9.15,-2.15)--(10.15,-2.15);
 \node[anchor=west] at (10.3,-2.15) {Path to minimum};
\end{tikzpicture}
\caption{Retain the first two children. A detour through $B$ and the highlighted paths starts at $b_2$ and supplies the minima $b_3,b_4$ of the two detached subtrees.}\label{fig:prune}
\end{figure}
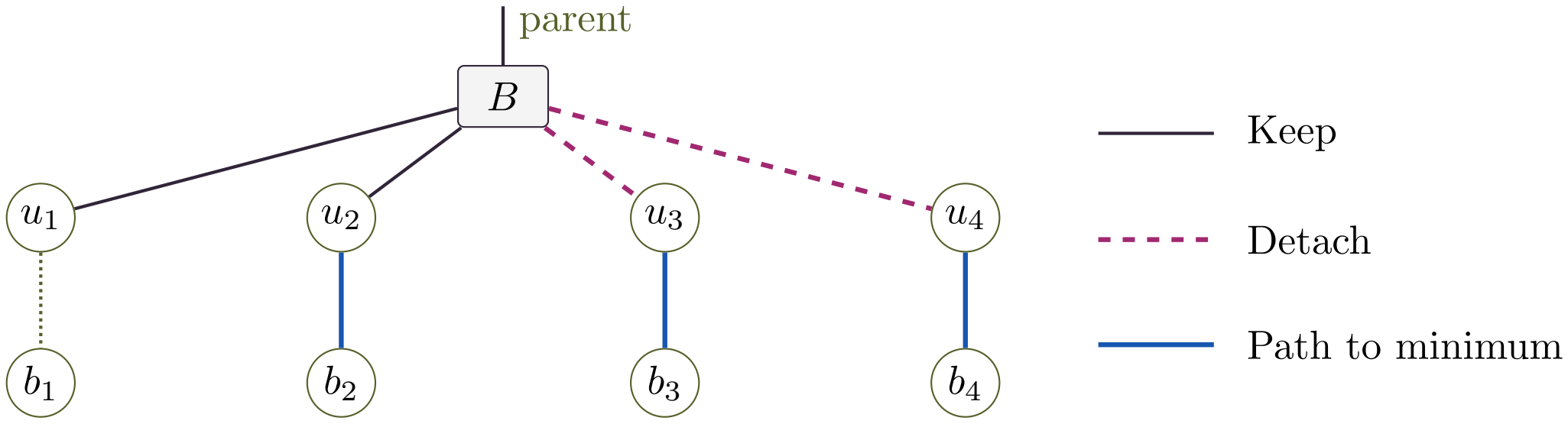

\lab{Paying for each new component's minimum}
In Section~\ref{sec:euler} we will account for every visit except those to the minimum of each remaining component. By property~(1) we may ignore the minimum of each original tree. Each child detached at $B$ starts a component with minimum $b_i$ for some $i\ge3$. We owe it one visit since it was a leaf.

For $\ell\ge3$ take the cycle of $B$ and the cycles along the paths from $u_i$ to $b_i$ for all $i\ge2$. Splice adjacent cycles at their common sites. One detour from $b_2$ supplies every $b_i$ with $i\ge3$.

Why start at $b_2$? A path from above continues through the first child, whereas the paths added here start in other children. Thus no block lies on two of these downward paths. A block can occur once on a path and once at the junction of several paths. The total cost is at most $2C$.
\subsection{Walking around a tree}\label{sec:euler}
In each remaining tree take a depth-first walk starting and ending at its root, either the original block or the top node of a detached subtree. This is an Euler tour with one copy of each edge in each direction. Write down only the labels encountered, including both ends if the top node is labelled. An isolated node is written once.

\lab{Counting visits}
A labelled node of original degree $a$ has kept all $a-1$ child blocks, even if we cut its parent edge. We write its label on first reaching it and after each child block, exactly $a$ times. Between successive visits to this node we see an earlier label, since the child branch had one by property~(2) and kept its minimum. Between visits to different nodes of the same label, the walk follows their connecting path and hence also sees an earlier label by property~(3).

For example, root Figure~\ref{fig:forest} at the leftmost block. Its child subtrees have minima $0,1,3$. We detach $3$ and pay for its visit from $1$. Visiting the remaining children in order of their minima gives
\[
0,\ 4,\ 2,\ 4,\ 1,\ 4,\ 2,\ 4.
\]
We must put the four occurrences of $4$ on four different detours.

\lab{One insertion at a time}
Reveal the positions in increasing order of their labels, breaking ties from left to right. Join consecutive visible positions by a link. Regard each link as an undirected edge on the \emph{sites}, so equal labels denote a single vertex. Keep parallel edges distinct. We maintain a partition of these links into trees, which can share sites. Each tree counts one visit to every site in it except its minimum. We assign cycles to the links only after all positions are visible.

We begin with the unique minimum and no links. Every subsequent position with label $v$ has only earlier labels as visible neighbors, since any two occurrences of $v$ have an earlier label between them. If we insert $v$ at either end, its one link forms a tree and counts a visit to $v$. Otherwise we replace a link $ab$ by $av,vb$ in a tree $T$.
\begin{itemize}
\item If $v$ is new to $T$, subdivide $ab$ by $v$. The tree now counts one visit to $v$.
\item If $v$ is already in $T$, deleting $ab$ gives two components. Use the new link from $v$ to the component missing $v$ to reconnect the tree. The other link forms a separate tree counting one more visit to $v$.
\end{itemize}
\begin{figure}[ht]
\centering
\begin{tikzpicture}[x=1cm,y=1cm,font=\small,>=stealth,
 vertex/.style={draw=ink,fill=white,circle,minimum size=.56cm,inner sep=0pt},
 added/.style={vertex,draw=sea,text=sea,fill=sea!6}]
 \foreach \x/\k in {0/0,1.28/2,2.56/1}{
   \node[vertex] (old\k) at (\x,0){$\k$};
 }
 \draw[rust,very thick,dashed] (old0)--(old2);
 \draw[ink,thick] (old2)--(old1);
 \draw[->,slate] (3,0)--node[above]{first $4$}(4.65,0);
 \node[vertex] (a) at (5.15,0){$0$};
 \node[added] (v) at (6.15,0){$4$};
 \node[vertex] (b) at (7.15,0){$2$};
 \node[vertex] (c) at (8.15,0){$1$};
 \draw[ink,thick] (a)--(v)--(b);
 \draw[rust,very thick,dashed] (b)--(c);
 \draw[->,slate] (8.65,0)--node[above]{next $4$}(10.02,0);
 \node[vertex] (A) at (10.5,0){$0$};
 \node[added] (V) at (11.52,0){$4$};
 \node[vertex] (B) at (12.57,.45){$2$};
 \node[vertex] (C) at (12.57,-.45){$1$};
 \draw[ink,thick] (A)--(V)--(B) (C)--(V);
 \node[added] (U) at (13.76,0){$4$};
 \node[vertex] (D) at (14.76,0){$2$};
 \draw[rust,very thick] (U)--(D);
\end{tikzpicture}
\caption{The first $4$ subdivides the link $0$--$2$. The next replaces $2$--$1$. We reconnect the tree using $4$--$1$, leaving $4$--$2$ for a second visit. Dashes mark the link to be replaced.}\label{fig:restore}
\end{figure}
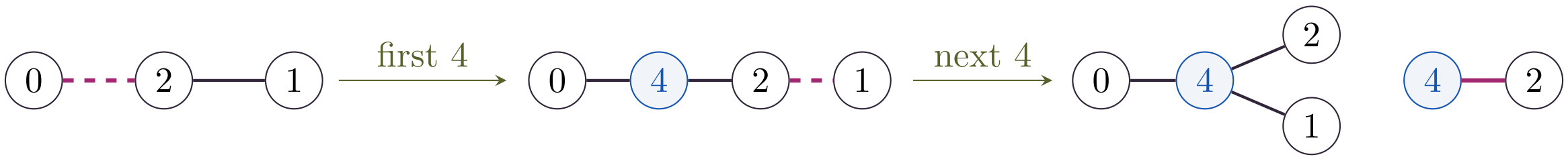
The modified tree retains all its sites and its old minimum, so no visit is lost. Thus each position after the first adds one visit to its label. In the example, revealing the labels $0,1,2$ gives the visible positions $0,2,1,2$. The links $0$--$2$ and $2$--$1$ form one tree. The last link $1$--$2$ forms another. Figure~\ref{fig:restore} shows what happens to the first tree.

\lab{From links to detours}
Once all positions are visible, each link goes through exactly one block. Use a copy of that block's directed cycle. In each link tree start at its minimum and splice the cycles at shared sites. Each cycle can be entered at either endpoint of the link and followed in its given direction. Each block has degree at most three. Each passage through it uses a different incoming edge, so it accounts for at most three links. The total cost is at most $3C+2C=5C$. Lemma~\ref{lem:forest}(1) gives all required visits.
\end{proof}

\section{Tour coverage: constructing rooted tours}\label{sec:splice}
We use the detours of Lemma~\ref{lem:offers} to construct the list of Lemma~\ref{lem:cover}.
Start with $R$ stationary tours at $r$. A site $v$ is \emph{covered} once $D_v$ different tours visit it. For coverage, only how many tours on the list visit $v$ matters. Inserting a detour on a tour that already visits $v$ cannot help cover $v$.

A \emph{level} consists of all sites of one demand $\theta$. Process the levels in decreasing order of $\theta$. The root is covered from the start. On each level we do two things.
\begin{enumerate}
\item Use the covered sites as depots to cover the rest of the level.
\item Use detours originating here to help cover lower levels.
\end{enumerate}
We explain the second step first. It will guarantee enough depots for the first step on every subsequent level.

\subsection{Sending visits to lower levels}
Take a detour $Q$ from a covered site $u$. We can insert $Q$ at cost $c(Q)$ on any tour through $u$. A target is an uncovered site $v$ on $Q$ with $D_v<D_u$. Of the tours through $u$, at least half miss $v$. Indeed, at least $D_u$ tours visit $u$ and fewer than $D_v\le D_u/2$ tours visit $v$. Different targets can favor different tours.

\lab{A greedy rule}
Give every site weight one initially. These temporary weights are independent of the prizes. For each detour make up to $16$ insertions. At every insertion use the current targets.
\begin{itemize}
\item Choose a tour through $u$ missing the largest total weight of targets. Insert $Q$ on it.
\item Halve the weight of every target newly visited by this tour. Multiply the weight of each other target by $3/2$.
\end{itemize}
Weights outside the target set stay unchanged. Stop early if no targets remain. Keep the weights across detours and levels.

\lab{An example}
Suppose the targets are $a,b,c$, all of weight one. Of the $18$ tours through $u$, six visit only $a$ among the targets, six only $b$ and six only $c$. Let $D_u=16$ and $D_a=D_b=D_c=8$, with no further visits to the targets. If we choose a tour already visiting $a$, the weights become $3/2,1/2,1/2$. All three are still targets. The next choice must miss $a$.

\begin{lemma}\label{lem:insert}
Every site $v$ supplied by at least $D_v/2$ detours from higher levels is covered before its own level is processed.
\end{lemma}
\begin{proof}
By averaging over the tours through $u$, the chosen tour misses at least half the target weight. Halving at least half the target weight and multiplying the rest by $3/2$ changes its total by a factor at most $(1/2)(1/2)+(1/2)(3/2)=1$. Total weight never exceeds $n$.

Suppose $v$ is still uncovered when we reach its level. Then $v$ was a target in all $16$ insertions of each of the indicated detours, so its weight was updated at least $16(D_v/2)=8D_v$ times. Fewer than $D_v$ updates could halve it, since each halving puts $v$ on a new tour. Its weight is therefore at least
\[
2^{-D_v}(3/2)^{7D_v}>2^{D_v}>n,
\]
a contradiction. This is the only use of the lower bound $D_v\ge n$.
\end{proof}

For equal demands the missing fraction could be as small as $1/D_u$. We cover such sites together, by adding the same walk to a set of $\theta$ tours.
\subsection{Covering one level}
Fix $V_\theta=\{v:D_v=\theta\}$. Make its already covered sites depots. There is always a depot. The top level contains $r$. On any other level, let $v$ be the earliest site. A detour supplying $v$ starts at a site $u\prec v$, so $D_u>D_v=\theta$; thus Lemmas~\ref{lem:offers} and~\ref{lem:insert} make $v$ a depot.

\begin{lemma}[{\citealp[Theorem~3.2]{journal:christalla:ARXIV:26}}]
In a directed metric with a nonempty set of depots, let $f$ be a nonnegative circulation entering every nonempty set of nondepots to extent at least one. There exists a deterministic polynomial-time algorithm that finds closed walks from depots covering all nondepots at total cost at most $15c(f)$.
\end{lemma}

Indeed, balance gives $f(\delta^+U)=f(\delta^-U)$, so the entering-cut condition is equivalent to $f(\delta^+U)+f(\delta^-U)\ge2$. Minimize cost subject to these conditions, separating cuts by minimum cuts from the contracted depots. Apply the cited theorem to the optimum with $15>12+2\sqrt2$. Each weak component of the resulting balanced multigraph contains a depot and gives an Eulerian walk. If arc multiplicities are large, decompose into simple cycles by bottleneck subtraction and keep one copy of each. This preserves support and balance with polynomial size.

\lab{Finding the walks}
Let $J_\theta$ be the total cost of detours originating on this level. Shortcut each of them to the sites of $V_\theta$ it visits. The resulting closed walks give a circulation of cost at most $J_\theta$.

Take a nonempty set $U$ of nondepots on this level and let $v$ be its earliest site. At least $\theta$ detours supply $v$ by Lemma~\ref{lem:offers}. Fewer than $\theta/2$ come from higher levels, since otherwise $v$ would be a depot by Lemma~\ref{lem:insert}. All others start at earlier sites of this level, hence outside $U$. Even after shortcutting they enter $U$. Thus
\[
\text{capacity entering }U\ \ge\ \theta/2.
\]
Scale the circulation by $2/\theta$ and apply the multi-depot theorem. The resulting walks cost at most $30J_\theta/\theta$ in total.

\lab{Using the walks}
For each walk select any $\theta$ tours through its depot, which is already covered. Insert it in all of them. This covers the level at cost at most
\[
\theta\cdot 30J_\theta/\theta=30J_\theta.
\]
Now process the detours originating on this level by the greedy rule, at cost at most $16J_\theta$. Proceed to the next level.

\begin{proof}[Proof of Lemma~\ref{lem:cover}]
Every nonroot site $v$ is on a fraction at least $D_v/R\ge\min\{1,2y_v\}$ of the tours. By Lemma~\ref{lem:offers} the total cost of the $R$ tours is at most
\[
(30+16)\sum_\theta J_\theta\le 46\cdot 5C\le 2300RB.
\]
Thus we may take $K=2300$. Each split reduces the arc count. The walks around the trees traverse each edge twice, and the detours use at most five copies of each block. Each insertion adds a polynomial-size walk.
\end{proof}

\begin{proof}[Completion of Theorems~\ref{th:budget} and~\ref{th:direct}]
Adding back the root prize, Lemma~\ref{lem:tour-from-list} gives the tour guarantee with $\beta=2K+2$. Lemma~\ref{lem:stroll} gives the stroll guarantee with $\alpha=120\beta$. The reductions of Section~\ref{sec:applications} finish the proof.
\end{proof}
\section{OTW: discretizing and ordering cuts}\label{sec:grid}
We turn to Theorem~\ref{th:main}. We use fresh notation, write $[j]=\{1,\ldots,j\}$, and work in the metric closure as in Section~\ref{sec:applications}. On a stretch of a walk, the ordinary orienteering algorithm of Theorem~\ref{th:direct} approximates the maximum prize obtainable from customers whose windows contain the whole stretch. We must decide where and when consecutive stretches meet. We reduce the choices to a finite set and decide in which order to try them.

Clip every window to $[0,B]$ and drop empty windows. By Section~\ref{sec:applications} we need only unit prizes. Here $n$ is the number of customers in the unit-prize instance. Try each $k\in[n]$ and keep the best answer, including direct travel. We analyze the guess $k=\OPT$. Multiply all times and distances $c$ by a common denominator. A feasible order now has an integral schedule by serving as early as possible. Pin $s$ at time $0$ and $t$ at time $B$, waiting at the end if necessary.

\begin{lemma}[Service times]\label{lem:clocks}
In polynomial time we can construct a list $\mathcal G$ of integer times including $0$ and $B$. Every feasible order of distinct customers has a feasible subsequence of at least half its size with all service times in $\mathcal G$ and both pins unchanged.
\end{lemma}
Appendix~\ref{app:clocks} proves the lemma. Each retained time is estimated from a window endpoint and one directed distance. Removing some services gives room to round all the estimates together.

\subsection{Cuts at a common site and time}
An \emph{event} specifies a site and a time. Pair every customer site and both endpoint sites with every time in $\mathcal G$ to form $\mathcal P$. Write $t(A)$ for the time of event $A$ and use $A$ also for its site. Put
\[
A\preceq E\quad\Longleftrightarrow\quad c(A,E)\le t(E)-t(A).
\]
The relation is transitive: if $A\preceq e\preceq E$, then $c(A,E)\le c(A,e)+c(e,E)\le t(E)-t(A)$. A \emph{record} $a=(A,E)$ with $A\preceq E$ asks for travel between these events. Its interval and its set of feasible cuts, called its \emph{cone}, are
\[
I(a)=[t(A),t(E)],\qquad K(a)=K(A,E)=\{e\in\mathcal P:A\preceq e\preceq E\}.
\]
A cut $e\in K(a)$ gives records $(A,e)$ and $(e,E)$. They meet at exactly the same site and time, so their walks concatenate. A cut tree is a binary tree of records formed by such cuts. Times may coincide and events may repeat. The root record is $(S,T)$ with $S=(s,0)$ and $T=(t,B)$.

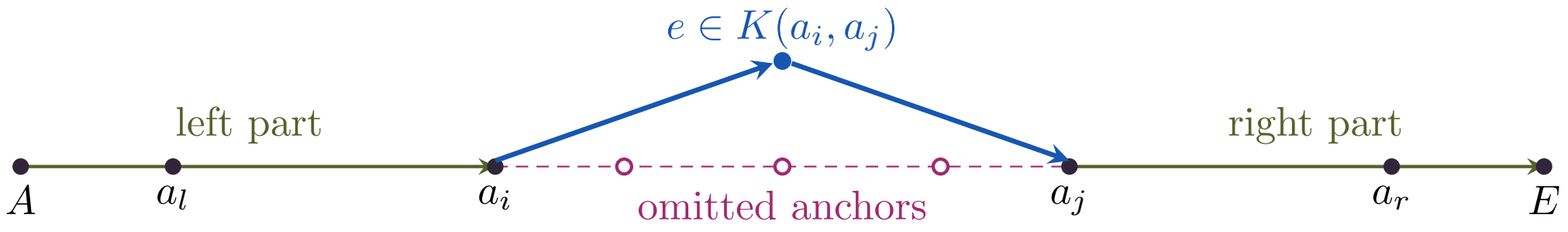
\begin{figure}[ht]
\centering
\begin{tikzpicture}[x=1cm,y=1cm,font=\small,>=stealth]
 \draw[slate,thick,->] (0,0)--(4.05,0);
 \draw[slate,thick,->] (8.95,0)--(13,0);
 \draw[rust,densely dashed] (4.05,0)--(8.95,0);
 \foreach \x/\s in {0/A,1.3/a_l,4.05/a_i,8.95/a_j,11.7/a_r,13/E}
  {\fill[ink] (\x,0) circle (2pt);\node[below] at (\x,-.03) {$\s$};}
 \foreach \x in {5.15,6.5,7.85} {\draw[rust,thick,fill=white] (\x,0) circle (1.8pt);}
 \draw[sea,very thick,->] (4.05,.05)--(6.42,.88);
 \draw[sea,very thick,->] (6.58,.88)--(8.95,.05);
 \node[sea,above,inner sep=1.5pt] at (6.5,.93){$e\in K(a_i,a_j)$};
 \fill[sea] (6.5,.9) circle (2.15pt);
 \node[rust,below] at (6.5,-.07){omitted anchors};
 \node[slate,above] at (1.95,.06){left part};
 \node[slate,above] at (11.05,.06){right part};
\end{tikzpicture}
\caption{Omitting the open circles lets the two parts meet at any event $e$ reachable from $a_i$ and able to reach $a_j$ in time. The site of $e$ need not occur on the comparison walk.}\label{fig:anchor}
\end{figure}

Apply Lemma~\ref{lem:clocks} to an optimum. Its $m\ge k/2$ retained services give a \emph{comparison} walk with events, called \emph{anchors},
\[
S\preceq a_1\preceq\cdots\preceq a_m\preceq T.
\]
A record $(A,E)$ encloses the block $[l,r]$ of ranks if $A\preceq a_l$ and $a_r\preceq E$. For $l\le i<j\le r$, we can cut at \emph{any} event of $K(a_i,a_j)$ by omitting the services strictly between ranks $i$ and $j$. The two records then enclose $[l,i]$ and $[j,r]$. Figure~\ref{fig:anchor} illustrates the freedom this gives us.

When two services coincide, their common event is a valid cut. Section~\ref{sec:score} handles credits at shared times.

\subsection{Ordering the cuts}\label{sec:hit}
In Figure~\ref{fig:anchor} any cut in the smaller cone $K(a_i,a_j)$ works. The algorithm does not know this cone. We order all cuts of the current record so that every large cone is hit early. We can then charge for a cut by the number of digits needed to specify its position.

\lab{Parameters}
Choose the smallest power of two $d\ge64$ with $d^{d^2}\ge k+2$. Refining by a factor of $d$ in each of $d^2$ rounds will suffice to separate $k$ ranks. Set $M=2+n+|\mathcal P|$ and choose the smallest power of two $L$ with
\[
L\ge 3\lceil\log M\rceil,\qquad L^{d^2}\ge M.
\]
We use base $L$ to write cut positions. By minimality,
\begin{equation}\label{eq:scales}
d^2\log d=\Theta(\log k),\qquad d=\Theta(\ph(k)),\qquad L^{d^2}=M^{O(1)}.
\end{equation}
By minimality, $L<2\max\{3\lceil\log M\rceil,M^{1/d^2}\}$. Since $d^2=O(\log M/\log\log M)$, both $(6\lceil\log M\rceil)^{d^2}$ and $2^{d^2}M$ are polynomial in $M$.

\lab{One order per record}
Fix $a$. There are at most $M^2$ cones $K'\subseteq K(a)$, each specified by two events. Give each cone initial weight one and let $p=p(K')=|K'|/|K(a)|$. Repeat the following steps until every cone has been hit.
\begin{enumerate}
\item Multiply the weight of each remaining cone by $1+p$, so larger cones gain weight faster.
\item Choose the event of $K(a)$ that hits the largest total weight. Append it to the order and remove all cones containing it.
\end{enumerate}
Break ties consistently and append any unused events at the end. Each step adds a new event, so the order can be computed in polynomial time.

The total remaining weight never increases. A uniform event of $K(a)$ would miss a given cone with probability $1-p$. Its expected remaining weight would therefore be $(1+p)(1-p)\le1$ times its old weight. The greedy choice leaves at most this expected total.

If the first event in $K'$ has position $r$, counting from one, then $K'$ survived $r-1$ steps. Thus $(1+p)^{r-1}\le M^2$. Since $\log(1+p)\ge p$, we have $(r-1)p\le2\log M$ and hence $r\le 3\log M/p\le L/p$. Thus the number $t$ of base-$L$ digits of $r$ satisfies
\begin{equation}\label{eq:index}
t\le 1+\log_L r\le 2+\log_L\frac{|K(a)|}{|K'|}.
\end{equation}

\lab{A budget for each search}
Divide each path of the cut tree into \emph{epochs}. A counter starts at zero and a cut is allowed whenever it is below $d^2$. For a cut of $t$ digits, add $t+d$ on the left and $t$ on the right. A left turn costs more because the left search can take customers away from the right. After $d$ left turns the counter is at least $d^2$, so there can be no further cut in this epoch.

We may start a new epoch at any record, resetting the counter. Allow $J=64d$ epochs per path. Within one epoch the positions on a path use at most $2d^2$ digits in total. Even the last position has at most $d^2$ digits, since $|K(a)|\le|\mathcal P|<M\le L^{d^2}$.

\lab{Counting calls}
After the digits for each cut, write one of two extra symbols to indicate the chosen child. Starting at the given record we can read this string to recover the entire path to a call. Each cut uses at least one digit, so there are at most $2d^2$ cuts and at most $4d^2$ symbols suffice. By~\eqref{eq:scales} the number of calls in one search is at most
\begin{equation}\label{eq:size}
\sum_{i=0}^{4d^2}(L+2)^i=M^{O(1)}.
\end{equation}
Section~\ref{sec:batch} fits a constant fraction of the optimal visits into $J$ epochs. Section~\ref{sec:price} shows why the loss in prize is proportional to the number of epochs \emph{plus} the maximum number of left turns in one epoch. Both are $O(d)$.
\section{OTW: a cut tree for many customers}\label{sec:batch}
\begin{lemma}\label{lem:batch}
There is a binary tree of cuts obeying the epoch rules with at least $k/4$ distinct comparison customers assigned to separate leaves enclosing their anchors.
\end{lemma}

\begin{proof}[Proof of Lemma~\ref{lem:batch}]
We partition the ranks $1,\ldots,m$ before choosing any events. One bound will control both the number of anchors lost and the number of digits needed to specify the cuts. Only this proof uses the ranks of the anchors.

\lab{A grid with one shift}
Put $D=d^2$. Start with one block and refine it in $D$ rounds at spacings
\[
s=d^{D-1},\,d^{D-2},\,\ldots,\,d,\,1.
\]
Fix an integer $b$. At spacing $s$ put a boundary after every rank $1\le x<m$ with $x\equiv b\pmod s$. Old boundaries stay in place. Each block entering the round has at most $ds$ ranks, initially because $m\le k\le d^D$. The last round gives singletons.

In each block make the new cuts from left to right, continuing on the right after each cut. A path therefore turns left at most once per round. Figure~\ref{fig:shift} shows one round.
\begin{figure}[ht]
\centering
\begin{tikzpicture}[x=.95cm,y=1cm,font=\small]
 \draw[slate,thick] (0,.67)--(11.9,.67);
 \draw[slate,thick] (0,0)--(11.9,0);
 \foreach \x in {0,11.9}{
   \draw[ink,thick] (\x,.58)--(\x,.76) (\x,-.09)--(\x,.09);
 }
 \foreach \x in {1.4,6.4,11.4}{
    \draw[rust,densely dotted] (\x,0)--(\x,.67);
    \draw[rust,very thick] (\x,.53)--(\x,.81) (\x,-.14)--(\x,.14);
 }
 \foreach \x in {.4,2.4,3.4,4.4,5.4,7.4,8.4,9.4,10.4}
   {\draw[sea,thick] (\x,-.1)--(\x,.1);}
 \node[anchor=east,text=slate] at (-.19,.67){spacing $ds$};
 \node[anchor=east,text=slate] at (-.19,0){spacing $s$};
 \draw[sea,<->] (2.4,.29)--node[above,inner sep=1pt]{$s$}(3.4,.29);
 \draw[slate,->] (6.55,.25)--node[above,inner sep=1.3pt,font=\footnotesize]{cut from left to right}(11.24,.25);
\end{tikzpicture}
\caption{One shift for both grids. The old boundaries (brown) stay fixed. At the next spacing we insert the green boundaries within each block.}\label{fig:shift}
\end{figure}
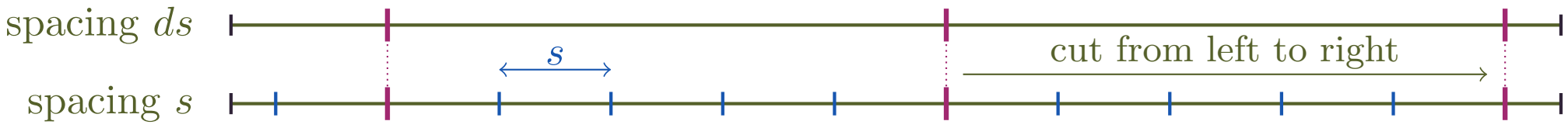
\lab{The price of a boundary}
At spacing $s=d^j$ we give a new boundary at $x$ a radius $g=\lfloor s/d^4\rfloor$. This lets us choose any cut between anchors $a_{x-g}$ and $a_{x+1+g}$. Write $a_0=S$, $a_{m+1}=T$ and clamp indices to this range. For any integer $i$ put
\begin{equation}\label{eq:rankcone}
K_i(x)=K(a_{x-\lfloor d^i\rfloor},a_{x+1+\lfloor d^i\rfloor}).
\end{equation}
The allowed cone is $K_{j-4}(x)$, since $g=\lfloor s/d^4\rfloor=\lfloor d^{j-4}\rfloor$. The larger cone $K_{j+2}(x)$ extends $d^2s$ ranks on each side. We will show that it contains the current record's cone. By~\eqref{eq:index} the following quantity will then bound the number of digits for this cut:
\[
u_j(x)=2+\log_L\frac{|K_{j+2}(x)|}{|K_{j-4}(x)|}.
\]
For fixed $x$ the cones are nested. In the sum over $j$, the increase from $\log_L|K_i(x)|$ to $\log_L|K_{i+1}(x)|$ occurs only when $i-1\le j\le i+4$, hence at most six times. Hence
\[
\sum_{j=0}^{D-1}u_j(x)\le 2D+6\log_L M\le 8D.
\]

\lab{Choosing the shift}
Give each new boundary weight $s\,u_j(x)$ and let $W$ be the sum of these weights. The factor $s$ reflects the size of the block being split. Among shifts $0,\ldots,d^{D-1}-1$, a fraction $1/s$ put $x$ on the grid at spacing $s$, since $s=d^j$ divides $d^{D-1}$. It may already be an old boundary. Some shift therefore satisfies
\begin{equation}\label{eq:weight}
W\le\sum_{x=1}^{m-1}\sum_{j=0}^{D-1}
\frac1s\,s\,u_j(x)\le8mD,\qquad s=d^j.
\end{equation}
Fix this shift for the rest of the proof. The algorithm itself never needs to compute it.
\lab{Which ranks to keep}
Each boundary has two effects. We account for both before choosing any events.
\begin{enumerate}
\item \emph{Room to move the cut.} With a boundary at $x$ of radius $g$, set aside the $dg$ ranks on each side, namely $x-dg+1,\ldots,x+dg$, ignoring ranks outside $[m]$. See Figure~\ref{fig:ranks}. The loss is at most $2dg\le2s/d^3$ per boundary. Using $u_j(x)\ge1$ and~\eqref{eq:weight}, the total loss is at most
\[
2W/d^3\le16m/d\le m/4.
\]
\item \emph{Cost of finding the cut.} Charge $u_j(x)$ to every rank in the block being split. At most $ds$ ranks get this charge. Each rank determines a root-to-leaf path, so the total charge to all ranks is at most
\[
dW\le8md^3.
\]
Set aside the ranks charged more than $32d^3$, at most $8md^3/(32d^3)=m/4$ ranks.
\end{enumerate}
At least $m/2\ge k/4$ ranks remain. Keep their paths and make unused siblings empty leaves. The blocks specify which ranks to separate. Their records need only enclose the retained anchors.
\begin{figure}[ht]
\centering
\begin{tikzpicture}[x=1cm,y=1cm,font=\small]
 \fill[rust!13] (2.2,-.16) rectangle (9.8,.16);
 \fill[sea!40] (5.25,-.16) rectangle (6.75,.16);
 \draw[ink,thick] (0,0)--(12,0);
 \node[ink,above,inner sep=2pt] at (6,.18){$x$};
 \draw[rust,very thick] (2.2,-.18)--(2.2,.18) (9.8,-.18)--(9.8,.18);
 \draw[sea,thick] (5.25,-.18)--(5.25,.18) (6.75,-.18)--(6.75,.18);
 \draw[ink,thick] (6,-.2)--(6,.2);
 \draw[slate,<->] (2.2,.36)--node[above,inner sep=1pt]{$dg$}(5.84,.36);
 \draw[slate,<->] (6.16,.36)--node[above,inner sep=1pt]{$dg$}(9.8,.36);
 \node[sea,below] at (6,-.18){allowed cut};
 \node[slate,below] at (1,-.18){outside};
 \node[slate,below] at (11,-.18){outside};
\end{tikzpicture}
\caption{At radius $g>0$, the cut can move by $g$ ranks on each side. We set aside a wider margin of $dg$ ranks so later cuts fit without moving this boundary again.}\label{fig:ranks}
\end{figure}
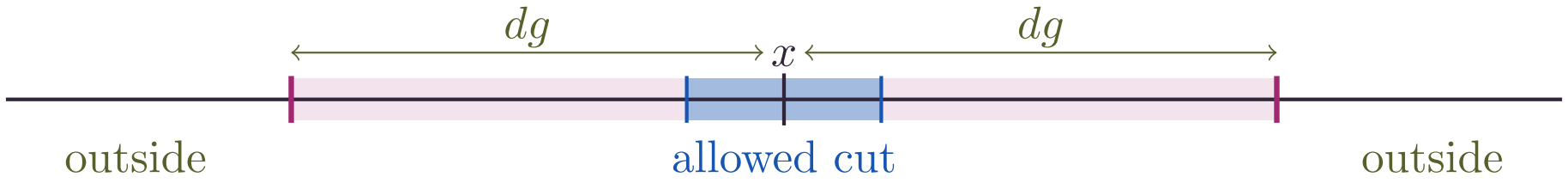
\lab{Fitting the events between the anchors}
Consider a block entering a round at spacing $s$ with a retained rank. Every inherited grid boundary of that block has radius $g'<s$. Otherwise $dg'\ge ds$, so the $dg'$ ranks set aside on that side would include the entire block, which has size at most $ds$. Since positive radii are powers of $d$, the old and new radii are all at most $s/d$.

Successive grid boundaries $x<y$ are at least $s$ apart. For $s>1$, their radii satisfy $g_x+g_y\le2s/d\le s-1$, so
\[
x+1+g_x\le y-g_y,
\]
also for $s=1$, when both radii vanish. Thus every event allowed at $x$ precedes every event allowed at $y$ in the relation $\preceq$. The fixed pins impose no further restriction, since we clamp to $a_0=S$ and $a_{m+1}=T$. This proves that every allowed cone lies inside the current record's cone, even as we make cuts from left to right. At spacing one each retained singleton's record encloses its anchor.

\lab{The number of digits}
For a cut at $x$ in record $a$, both ends of the block are within $ds$ ranks of $x$. Even adding $s/d$ for the radii, we stay within $d^2s$ ranks. By transitivity,
\[
K_{j-4}(x)\subseteq K(a)\subseteq K_{j+2}(x).
\]
Apply~\eqref{eq:index} to the inner cone. Take the first cut in this cone in the order for $a$. Its position uses at most $u_j(x)$ digits. Thus the charges cover all digits on every retained path.

\lab{Number of epochs}
A retained path uses at most $32d^3$ digits. With at most one left turn per round the counter increases by at most $32d^3+dD=33d^3$ in total. Reset only when forced before a cut. Each reset requires at least $d^2$ units, so there are at most $33d^3/d^2=33d$ resets and $33d+1\le J$ epochs suffice. An empty sibling needs no further cuts.
\end{proof}
\section{OTW: searching the cut tree}\label{sec:price}
Lemma~\ref{lem:batch} gives a cut tree with many distinct customers. We search just one epoch at a time. For each unfinished piece we keep an upper bound on how many customers it could contribute. If a search falls short, it gives a tighter bound and we try again.

\subsection{The algorithm}
A \emph{state} $a$ consists of a record and an epoch $j\in[J]$. In epoch one we use only the root. A customer is \emph{full} on an interval if its window contains the interval, and \emph{partial} if the window meets the interval without containing it. Let $U_a$ consist of the partial customers on the state's interval. At the root include the full customers as well. Before passing a piece to the next epoch we will have a chance to serve its full customers by ordinary orienteering.

\lab{One integer per state}
In a cut tree starting at $a$ and obeying the epoch rules, assign distinct customers $X\subseteq U_a$ to separate leaves. Each customer assigned to a leaf with record $b$ must have an event in $K(b)$ at its site and within its window. Empty leaves are allowed. We start with $V_a=|U_a|$ and maintain
\begin{equation}\label{eq:table}
V_a\ge |X|\qquad\text{for every such assignment } X.
\end{equation}
Thus $V_{\rm root}\ge k/4$ by Lemma~\ref{lem:batch}. The table need not record which customers we have served.

\lab{Searching at $a$}
Keep $U_a$ fixed as records shrink within this search. A search returns walks on some pieces of the interval, the set $A$ of distinct customers it credits there, and a list $Z$ of successor states for the remaining pieces. All endpoint events are fixed. Given a forbidden set $F$, only customers in $U_a\setminus F$ may be credited. Try the following options at each call and return one of maximum score $S$. Recall the ordinary orienteering factor $\rho$ from Section~\ref{sec:applications}.

\begin{enumerate}
\item \emph{Stop.} Run ordinary orienteering for customers in $U_a\setminus F$ that are full on the current interval. Wait out any unused time. Also try direct travel through each event in the current cone, crediting customers in $U_a\setminus F$ there. This handles a customer in $U_a\setminus F$ assigned to a leaf. Allow direct travel alone. Score each choice by $(J+1)\rho|A|$.
\item \emph{Pass.} If $j<J$, pass to the state $z$ with the same record in epoch $j+1$. Its score is $(1+1/J)V_z$. This is a table lookup.
\item \emph{Cut.} If the counter allows a cut, try each event in the cone, updating the counter as in Section~\ref{sec:hit}. Search the left child with $F$, then the right with $F\cup A_L$, where $A_L$ is the set of left credits. Combine the two results with score $S_L+S_R+|A_L|$. The bonus covers one possible loss per left credit.
\end{enumerate}
A stop has no successors, a pass has no credits and returns only $z$, and a cut combines the credits and successor lists of its two children.

\begin{figure}[ht]
\centering
\begin{tikzpicture}[x=1cm,y=1cm,font=\small]
 \filldraw[draw=sea,fill=sea!7] (0,0) rectangle (3.65,.6);
 \filldraw[draw=slate,fill=ink!4,dashed] (3.65,0) rectangle (8.35,.6);
 \filldraw[draw=sea,fill=sea!7] (8.35,0) rectangle (12,.6);
 \node at (1.825,.30){stop, credit $u$};
 \node at (6,.30){pass to $z$};
 \node at (10.175,.30){stop, credit $v$};
 \foreach \x in {0,3.65,8.35,12}{\fill[ink] (\x,.30) circle (1.7pt);}
 \node[slate,above,inner sep=1.2pt] at (3.65,.63){first cut};
 \node[slate,above,inner sep=1.2pt] at (8.35,.63){second cut};
\end{tikzpicture}
\caption{The current search fixes both outer walks. When we fill the middle interval, neither $u$ nor $v$ can earn credit there, even though the walk serves $v$ after this interval.}\label{fig:plan}
\end{figure}
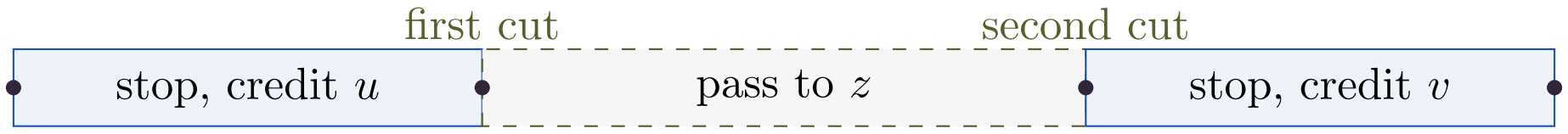

\lab{Building the walk}
Start a trial at the root with no credits. On reaching $a$, search with $F$ equal to the already credited members of $U_a$. If $S+|F|<V_a$, set
\[
V_a\gets\lfloor S+|F|\rfloor
\]
and restart from the root with the updated table and no credits. Otherwise keep the local walks, add $A$ to the credited set and process the successors in $Z$ one at a time with the growing set of credits. Figure~\ref{fig:plan} illustrates this order. Skip states of value zero by using direct travel. When a trial finishes, join the walks at their common events.
\subsection{Why the bounds hold}\label{sec:score}

\begin{lemma}\label{lem:search}
If the table satisfies~\eqref{eq:table}, a search at $a$ with forbidden set $F$ returns $S\ge |X\setminus F|$ for every assignment $X$ as in~\eqref{eq:table}.
\end{lemma}
\begin{proof}
Follow a cut tree realizing $X$, stopping each path at a leaf or when it enters the next epoch. We prove the claim from the leaves up, using the assignments below the current node and the forbidden set on entry to the call. At a terminal leaf the single-event option suffices for its one possible assignment.

\lab{At a pass}
Of the assigned customers outside $F$ here, let $f$ be full and $p$ partial on the current interval. The leaf records concatenate, so one walk can visit all assigned events in order. In particular it can serve the $f$ full customers. Stopping therefore earns at least $f/\rho$ credits and has score at least $(J+1)f$. The $p$ partial assignments remain eligible in the next state $z$. Keeping their leaves gives $p\le V_z$ by~\eqref{eq:table}. The two scores were chosen so that
\[
f\le \frac{S}{J+1},\qquad
p\le \frac{J S}{J+1},\qquad
f+p\le S.
\]

\lab{At a cut}
Try the comparison cut. The left subtree has at most $S_L$ assigned customers outside $F$ by induction. The right has at most $S_R$ after we forbid $A_L$, so before that it had at most $S_R+|X\cap A_L|\le S_R+|A_L|$. The sum of the two bounds is the score of this option.
\end{proof}

\begin{proof}[Proof of Theorem~\ref{th:main}]
Since $|X|\le S+|F|$ and $|X|$ is integral, every update preserves~\eqref{eq:table}. Each restart lowers one integer in $[0,n]$. There are at most $JM^2$ states, hence at most $nJM^2$ restarts.

\lab{A completed trial}
For each occurrence of a state $a$, let $A_a$ be its new credits, $F_a$ its forbidden set on entry and $Z_a$ its list of successors. Each credit contributes $(J+1)\rho$ at its stop and one more at each left turn on its path, at most $d$ times. Since $V_a\le S+|F_a|$,
\begin{equation}\label{eq:sum}
V_a\le |F_a|+\big((J+1)\rho+d\big)|A_a|+
(1+1/J)\sum_{z\in Z_a}V_z.
\end{equation}
Expand~\eqref{eq:sum} from the root, counting each occurrence separately. A term from epoch $j$ appears with multiplier $(1+1/J)^{j-1}\le\mathrm e$. Because the credited set grows throughout the trial, $g=\sum_a|A_a|$ counts distinct customers. Thus
\[
k/4\le V_{\rm root}\le\mathrm e\left(\big((J+1)\rho+d\big)g+\sum_a|F_a|\right).
\]

\lab{Where a single window matters}
The root starts with no credits. In each later epoch the intervals have disjoint interiors, since each search passes on disjoint pieces except for shared endpoints. For a customer to be partial on $[x,y]$ we need
\[
x<R_v\le y\qquad\text{or}\qquad x\le D_v<y.
\]
Each condition holds on at most one interval. At a shared endpoint only the left interval can count a release and only the right one a deadline. A singleton counts neither. Thus each credited customer contributes at most twice per epoch to the sum, so $\sum_a |F_a|\le 2Jg$. Together with the preceding bound, this gives $k\le4\mathrm e\big((J+1)\rho+d+2J\big)g=O(J)g$.

\lab{Running time}
Each positive nonroot entry requires a partial customer, hence a positive-length interval. Each epoch uses at most $|\mathcal G|$ such intervals per trial. Each search takes polynomial time by~\eqref{eq:size}. Together with the restart bound this gives polynomial time. This proves Theorem~\ref{th:main} since $J=O(\ph(k))$ and Section~\ref{sec:applications} handles general prizes.
\end{proof}
\section{OTW hardness: mapping time blocks to locations}\label{sec:lower}
For the lower bound in Theorem~\ref{th:gap}, fix an integer $q\ge2$ and put $h=q^2$. We first construct a map between two trees of height $h$. The first describes nested blocks of time and the second describes physical locations. A satisfiable instance admits a bijective map of the form defined below. Otherwise, from any block with at least $q$ levels left, every such map reaches only an $O(1/q)$ fraction of the locations $q$ levels below. Section~\ref{sec:sound} places prizes every $q$ levels to exploit this loss.

\subsection{Two kinds of triples}
Write $\YES$ and $\NO$ for satisfiable and unsatisfiable instances of 3-SAT of size $m$.
\begin{lemma}[{\citealp[Theorem~3.3]{journal:petrank:CC:94}}]
For an absolute constant $0<\delta<1$, a deterministic polynomial-time reduction produces a graph that is 3-colorable in the $\YES$ case and has at least a $\delta$ fraction of monochromatic edges under every 3-coloring in the $\NO$ case.
\end{lemma}
Discard isolated vertices. For each of the $M\ge1$ edges $e=uv$ form a triple $E_e=(u,v,w_e)$ with a new third vertex. Add one reference triple $E_0$ of new vertices permanently colored $1,2,3$, in order. There are $K\le3(M+1)$ vertices altogether. We require all colorings to respect the fixed colors. In the $\YES$ case a proper coloring extends to make every triple \emph{rainbow}, with one vertex of each color. In the $\NO$ case at least $\delta M$ edge triples fail to be rainbow.

\subsection{The map}
Set $T=hK$. A row $i$ will specify which nodes use the edge triple. With $L$ rows we give both trees $a=3TML$ children per internal node and $N=a^h$ leaves. The children of a time node $P$ have indices
\[
(t,e,i,s)\in[T]\times[M]\times[L]\times[3].
\]
They give a batch, an edge, a row and a slot in a triple. The batches allow time for travel in Section~\ref{sec:sound}. The physical tree replaces slot $s$ by a color $z$.

At $P$ choose a coloring $\chi_{P,t}$ for each batch, shared by all its edges and rows. Let $E(P,e,i)$ be the triple selected at $P$ by row $i$, either $E_e$ or $E_0$. The triple choices are fixed as specified below; only the colorings vary. Map root to root. Send each child of $P$ to a child of the image of $P$ according to
\begin{equation}\label{eq:cover-count}
(t,e,i,s)\ \longmapsto\ (t,e,i,\chi_{P,t}(v)),
\qquad v=\text{vertex in slot }s\text{ of }E(P,e,i).
\end{equation}
If every triple is rainbow, then $\{\chi_{P,t}(v):v\in E(P,e,i)\}=\{1,2,3\}$ for every $P,t,e,i$, so the map is a bijection at every depth.

\lab{How two errors can cancel}
Suppose two time nodes have the same image. For a fixed edge and color their edge triples might send two children and zero children, respectively. The total is two, just as for two rainbow triples. Switching just one of them to the reference triple changes the total.
\begin{center}
\small
\begin{tabular}{lll}
\toprule
Children sent to this color & Second uses $E_e$ & Second uses $E_0$\\
\midrule
First uses $E_e$ & $2+0=2$ & {\color{sea}$2+1=\mathbf{3}$}\\
First uses $E_0$ & {\color{sea}$1+0=\mathbf{1}$} & $1+1=2$\\
\bottomrule
\end{tabular}
\end{center}
To vary the choices across nodes, let $\operatorname{word}(P)$ be the word of slots on the path to $P$. Nodes with the same image have distinct words, since their $(t,e,i)$ indices agree at every step. We use these words to decide when to switch to the reference triple.
\subsection{Choosing the rows}
Choose a prime $h^3<p<2h^3$ by Bertrand's postulate and trial division. Use all $L=p^3$ rows $i=(x,u,b)\in\mathbb F_p^3$. Turn each word $\xi=s_1\cdots s_\ell$ into a polynomial $f_{\xi}(X)=\sum_{j=1}^\ell s_j X^{j-1}$, using zero for the empty word. Use the edge triple $E_e$ at $P$ exactly when
\[
\big( (u f_{\operatorname{word}(P)}(x)+b) \bmod p \big)<\lfloor p/2\rfloor,
\]
taking residues in $\{0,\ldots,p-1\}$. Otherwise use $E_0$. The construction includes every row. We sample a row only to count images.
\begin{lemma}\label{lem:decay}
In a $\NO$ instance, fix any choices of colorings. For any time node with at least $q$ levels below it, its descendants $q$ levels down have at most $C_0a^q/q$ distinct images, for an absolute constant $C_0$.
\end{lemma}
\begin{proof}
Follow a uniform path down the physical tree from the image of the given node. Count how many descendants of the given time node map to our position. This count starts at one and stays zero once it hits zero. We will bound the probability that it survives for $q$ steps.

\lab{One step}
Suppose $r$ time nodes $P$ map to the current position. Choose a uniform physical child $(t,e,i,z)$. Let $X$ count the children of these $r$ nodes mapping to it. The $r$ time nodes have $ra$ children in total, so $\E X=ra/a=r$; also $0\le X\le3r$.

\lab{Separating the words}
Suppose $r\le h$. The $r$ polynomials are distinct and have degree below $h$. At most $\binom r2 h<p/2$ values of $x$ cause a collision, by the root bound for each difference. Fix any other $x$. For distinct evaluations $c,c'$, the pair
\[
(uc+b,uc'+b)
\]
is uniform on $\mathbb F_p^2$ for uniform $u,b$, since the map has determinant $c-c'\ne0$. Thus the switches are pairwise independent. Each uses the edge triple with probability $\pi=\lfloor p/2\rfloor/p\in[1/3,1/2]$.

\lab{Why the variance grows with $r$}
Fix $t,e,z$ and such an $x$. Each node contributes one child of color $z$ for the reference triple. If the edge triple gives a different count, the variance of this contribution is at least $\pi(1-\pi)\ge 2/9$. For every node and batch, at least a $\delta$ fraction of edges fail to be rainbow. For each failing edge at least one of the three colors has a different count.

The conditional variances add by pairwise independence. Averaging over $t,e,z$ and using the fact that at least half the values of $x$ separate the words gives
\begin{equation}\label{eq:driftpre}
\Var X\ge \E_{t,e,z,x}\Var_{u,b} X
\ge \tfrac12\cdot\tfrac29\cdot\tfrac\delta3\,r
=\kappa r,\qquad \kappa=\delta/27.
\end{equation}

\lab{Survival for $d$ steps}
Put $\eta=\kappa/7$. We claim that the survival probability from $r$ nodes is at most $2r/(r+\eta d)$ for $1\le d\le q$. This bound is of order $r/d$ for small $r$ and reaches one at $r=\eta d$. It holds trivially for $r=0$ or $r\ge\eta d$, covering $d=1$.

For the step from $d$ to $d+1$ assume $0<r<\eta(d+1)\le h$. Put $s=\eta d$; then $r<\eta(d+1)\le2\eta d=2s$. By induction it suffices to bound $2\E[X/(X+s)]$. Replacing $X$ by its mean gives an upper bound by concavity. The variance tells us how much we save. Using $\E X=r$ gives
\[
\E\frac{X}{X+s}
=\frac r{r+s}-\frac{s}{(r+s)^2}\E\frac{(X-r)^2}{X+s}
\le\frac r{r+s}-\frac{\eta r}{(r+s)^2}
\le\frac r{r+s+\eta}.
\]
The equality follows by subtracting the tangent at $r$ before taking expectations. The first inequality uses $X+s\le 3r+s\le7s$ and~\eqref{eq:driftpre}. This proves the induction. Each physical descendant is equally likely, so the number of distinct images is $a^q$ times the survival probability, at most $2a^q/(1+\eta q)\le(2/\eta)a^q/q$. This proves the lemma with $C_0=2/\eta$.
\end{proof}
\section{OTW hardness: constructing the routing instance}\label{sec:sound}
We now use the tree map of Section~\ref{sec:lower} to construct an OTW instance.
A time node $P$ will be a block of duration $B_r$, where $r$ is its remaining height. Its physical counterpart has three arms of length $R_r$, one per color. Put
\[
B_0=4,\qquad R_r=ML B_{r-1},\qquad B_r=(3T+2K)R_r
\quad (1\le r\le h).
\]
The $a$ child blocks and one round trip per vertex fit since $aB_{r-1}+2KR_r=B_r$. Taking $T=hK$ bounds the resulting horizon by
\[
B=B_h=4N\left(1+\frac{2K}{3T}\right)^h\le 4\mathrm e N.
\]

\lab{The order of the children}
Starting with $[0,B]$, put one stage per vertex $v$ in each nonleaf block $P$. Reserve $R_r$ at each end of the stage. Between them put the batches $t=1,\ldots,T$. In batch $t$ put all child blocks $(t,e,i,s)$ for which $v$ occupies slot $s$ of $E(P,e,i)$, in any fixed order. There is at most one such slot per pair $(e,i)$, so the batch lasts at most $MLB_{r-1}=R_r$. Every child occurs once.
\begin{figure}[ht]
\centering
\begin{tikzpicture}[x=1cm,y=1cm,font=\small]
 \foreach \x/\name in {0/Out,2.7/Batch 1,4.6/Batch 2,6.5/$\cdots$,8.4/Batch $T$,10.3/Back}{
   \pgfmathsetmacro{\w}{ifthenelse(\x==0 || \x>10,2.7,1.9)}
   \draw[draw=slate,fill=ink!4] (\x,0) rectangle ++(\w,.7);
   \node at (\x+.5*\w,.35) {\name};
 }
 \draw[fill=sea!11,draw=sea,thick] (4.6,0) rectangle (6.5,.7);
 \node[sea] at (5.55,.35) {Batch 2};
 \draw[sea,dashed] (4.6,0)--(2.5,-.77) (6.5,0)--(10.5,-.77);
 \draw[draw=sea,fill=sea!5] (2.5,-.77) rectangle (10.5,-1.44);
 \foreach \x in {4.5,6.5,8.5} \draw[sea] (\x,-.77)--(\x,-1.44);
 \foreach \x/\k in {3.5/1,5.5/2,7.5/\cdots,9.5/{\le ML}} \node at (\x,-1.105) {$\k$};
 \draw[<->,slate] (0,.99)--(2.7,.99);
 \node[above] at (1.35,.99) {$R_r$};
 \draw[<->,slate] (4.6,.99)--(6.5,.99);
 \node[above] at (5.55,.99) {$\le R_r$};
 \node[above] at (9.65,.94) {Stage for vertex $v$};
 \node[below] at (6.5,-1.52) {Child blocks of duration $B_{r-1}$};
\end{tikzpicture}
\caption{A $\YES$ walk chooses one arm for the stage. Within any single batch there is too little time for a walk to collect prizes below two different arms.}\label{fig:stage}
\end{figure}
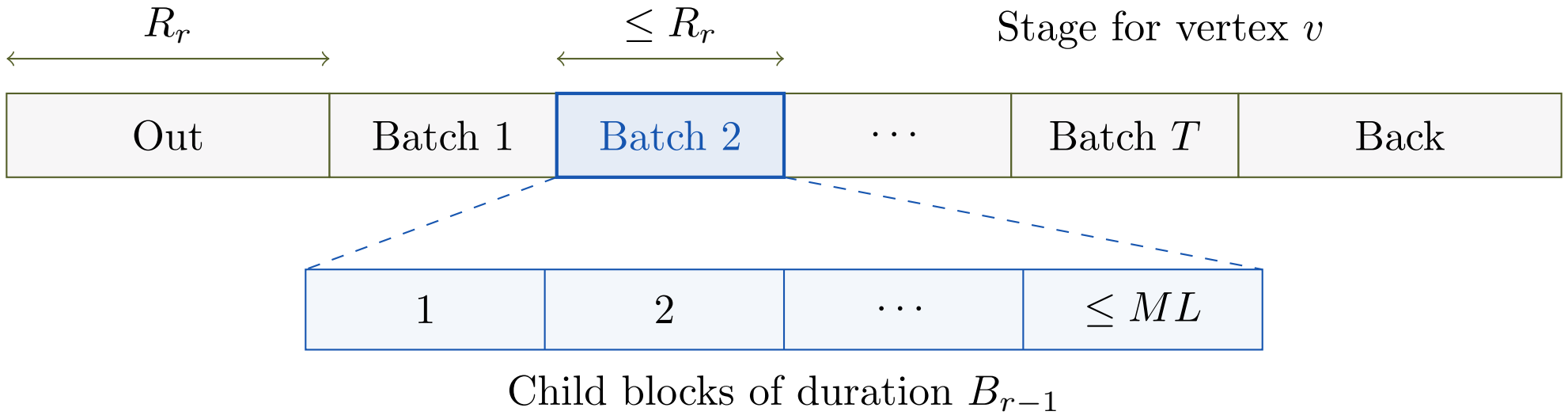

\lab{Locations and windows}
Start and finish at the physical root. At the far end of arm $z$, attach all physical children $(t,e,i,z)$ by identifying their roots with that endpoint. Their subtrees are otherwise separate. Give each physical leaf index $\lambda$ a separate stem of length $1/4$.

Call a time block $P$ \emph{compatible} with $\lambda$ if some choices in~\eqref{eq:cover-count} map $P$ to the corresponding ancestor of $\lambda$. Along the path to $P$, check at each step that the first three indices agree and that the target color respects any fixed color in the chosen slot. This suffices since each step prescribes a single color at a new time node.

For every compatible pair $(\lambda,P)$ with $P=[L_P,U_P]$ at a depth in
\[
\{0,q,2q,\ldots,q^2\}
\]
attach a private edge of length $1/[8(q+1)]$ to the tip of the stem of $\lambda$. The endpoint is a unit customer $(\lambda,P)$ with window $[L_P+1,U_P-1]$. These windows are laminar. Incomparable blocks have windows at least two time units apart.

\lab{A walk in the $\YES$ case}
Use one rainbow coloring throughout. In each vertex stage take the arm of its color, execute the child walks in order and return. Each child walk starts and ends at the arm endpoint. In a leaf block wait two units, traverse the assigned stem, visit the $q+1$ customers for the selected ancestors including the leaf, and return. This uses $2/4+2(q+1)/[8(q+1)]=3/4$ units after the wait. For a leaf block $P$, all these visits lie in its window $[L_P+1,L_P+3]$, since they occur between $L_P+2$ and $L_P+11/4$. Wait to fill the block. The bijection gives $(q+1)N$ distinct customers.
\subsection{Bounding the prize of any walk}
Choose one service time for each earned customer. A service of $(\lambda,P)$ certifies the path to $P$ and need not tell us anything about the choices below $P$.

\lab{One map for the entire walk}
We can choose all colorings in~\eqref{eq:cover-count} so that each served $(\lambda,P)$ maps $P$ to the corresponding ancestor of $\lambda$. Proceed downwards from the roots. Suppose all services certifying a path through a block $P$ agree on its image. This holds at the root. Fix a vertex stage $v$ in this block and a batch $t$. Consider only services certifying a child in this batch. Their times lie in the batch, of duration at most $R_r$. Serving customers on different arms of the assigned image requires at least $2R_r$ travel. If there are such services, they all use the same color, which compatibility allows for $v$. Assign it to $v$ in $\chi_{P,t}$. Otherwise choose any color allowed for $v$. Crucially, this single choice works for all edge and row indices in the batch. Compatibility already fixes $t,e,i$. This proves the induction.

\lab{Using a deeper service}
Group services by $(\lambda,\lfloor\tau\rfloor)$, where $\tau$ is the service time. The stems give distance at least $1/2$ between different leaf indices. Visiting three indices would take at least one unit of travel. Each $[t,t+1)$ therefore sees at most two indices, giving at most $2B$ groups. Within a group the blocks form a chain, since incomparable windows are two units apart or more. There is at most one service per depth in that chain, since each pair $(\lambda,P)$ identifies one customer.

Set aside the deepest service in each group, at most $2B\le8\mathrm e N<24N$ services in total. For every remaining service $(\lambda,P)$ at depth $j$, that deeper service certifies the path to $\lambda$ down to at least depth $j+q$. In the $\NO$ case, Lemma~\ref{lem:decay} leaves at most $C_0a^q/q$ possible images at this depth for a fixed $P$. Each image extends to $a^{h-j-q}$ leaves, and there is only one customer per pair $(\lambda,P)$. Thus at depth $j$ we count at most
\[
a^j\cdot(C_0a^q/q)\cdot a^{h-j-q}=C_0N/q
\]
remaining services. Summing over $j\in\{0,q,\ldots,(q-1)q\}$ gives
\[
\OPT_{\NO}\le 2B+C_0N\le CN,\qquad C=24+C_0.
\]

\subsection{Completing the reduction}
All customers have the same distance $L_*=\sum_{r=1}^h R_r+1/4+1/[8(q+1)]$ from the physical root. Attach a depot to the root by a new edge of length $L_*$. Shift all windows by $L_*$ and increase the budget by $2L_*$ for the two depot trips. Adding or removing these trips preserves the optimum. The customer sites and the depot are now distinct leaves at equal depth, so their distances form an ultrametric. Take the metric on these customer sites and the depot, and give the depot a unit-prize customer with window $[0,0]$. This increases the optimum by one and preserves laminarity.

For every physical leaf index $\lambda$, there is a customer $(\lambda,P)$ with $P$ the root block. Thus $N\le n\le(q+1)N^2+1$, where $N=a^{q^2}$ and $a=(mq)^{O(1)}$. The rows, both trees, all compatibility tests and the distance matrix take polynomial time in $N,m$. The total reduction time is $2^{O(q^2\log(mq))}$.

\begin{proof}[Proof of Theorem~\ref{th:gap}]
The optimal prize is at least $(q+1)N+1$ in the $\YES$ case and at most $CN+1$ in the $\NO$ case.
A factor better than $((q+1)N+1)/(CN+1)$ distinguishes $\YES$ from $\NO$ by testing whether the prize exceeds $CN+1$. Taking a sufficiently large constant $q$ rules out each constant factor unless $\mathsf P=\NP$.

If $\NP\not\subseteq\SUB$, then for some $\gamma>0$ there is no $O(2^{m^\gamma})$ algorithm for 3-SAT. Otherwise choosing a sufficiently small exponent absorbs the polynomial increase under each reduction to 3-SAT. Take $q=\lfloor m^\lambda\rfloor$ for a fixed $\lambda\in\mathbb{Q}$ with $0<\lambda<\gamma/3$. Since $\log n\ge q^2\log a\ge q^2$ and $\log n=O(q^2\log q)$, we have $\log\log n=\Omega(\log q)$ and $\ph(n)=O(q)$. Even an arbitrary fixed coloring earns $N$ distinct leaf-block customers by the same schedule, so $N\le\OPT\le n$. Hence $\log\log\OPT\ge\log\log N=\Omega(\log q)$, and $\ph(\OPT)=O(q)$. Either little-$o$ guarantee separates the cases for all large $m$ in time $2^{O(q^2\log m)}=2^{o(m^\gamma)}$, a contradiction.
\end{proof}

\appendix

\section{Rounding service times}\label{app:clocks}
\begin{proof}[Proof of Lemma~\ref{lem:clocks}]
Use every window endpoint $A$, including the pins, and every pair of sites $x,y$ to form estimates $S=A\pm c(x,y)$. Allow $x=y$. Put $N=n+2$. Around each estimate list the times in $[0,B]$ of the form
\[
\left\lfloor S+z\,2^e/N\right\rfloor,
\qquad |z|\le 6N,\quad 0\le e\le\lceil\log(B+1)\rceil,
\]
where $e,z$ are integers. This list is polynomial in the input size. To use it we need freedom to move each visit by an amount proportional to its estimation error.

\lab{Finding two possible shortcuts}
Fix a feasible integral schedule $\tau$, including the pins. At visit $i$ to site $v_i$ let $\sigma_i$ be the distance from $\tau_i$ to its nearer window endpoint. Choose the closest estimate $S_i$ and put $p_i=|\tau_i-S_i|/2$. Then $2p_i\le\sigma_i$.

For $p_i>0$ take the nearest visits $l<i<r$ on either side with $\sigma_l,\sigma_r<p_i$. The pins guarantee both. The direct trips $l$ to $i$ and $i$ to $r$ each have slack at least $p_i$. For instance, adding $c(v_l,v_i)$ to the nearer endpoint at $l$ gives an estimate, so
\[
2p_i\le\sigma_l+\big(\tau_i-\tau_l-c(v_l,v_i)\big).
\]
Since $\sigma_l<p_i$, the displayed inequality gives $\tau_i-\tau_l-c(v_l,v_i)>p_i$. For the other trip, subtracting $c(v_i,v_r)$ from the nearer endpoint at $r$ similarly gives $2p_i\le\sigma_r+\tau_r-\tau_i-c(v_i,v_r)$.

\lab{Keeping half the visits}
The intervals $[l,r]$ are gaps between consecutive visits with $\sigma<p_i$. Raising the threshold only subdivides gaps. Thus the inclusion-minimal intervals have disjoint interiors. In each such interval use the largest $p_i$ giving that interval. Keep $l,i,r$ and delete the interior of whichever side $[l,i]$ or $[i,r]$ has fewer interior visits. At least half the customers survive.

Every original interval contains a minimal one with threshold at least its own. Hence for each surviving $i$ with $p_i>0$ there is a hop between consecutive survivors inside $[l,r]$ with slack at least $p_i$.

\begin{figure}[ht]
\centering
\begin{tikzpicture}[x=1cm,y=1cm,font=\small,>=stealth]
 \draw[ink,thick] (0,0)--(2.4,0) (4.7,0)--(12.0,0);
 \draw[sea,very thick] (4.7,0)--(8.6,0);
 \draw[rust,thick,dashed] (2.4,0)--(4.7,0);
 \foreach \x in {0,1.2,2.4,4.7,6,7.3,8.6,10.3,12.0} {\fill[ink] (\x,0) circle (1.9pt);}
 \node[below] at (0,0){$l$};\node[below] at (12,0){$r$};\node[below] at (8.6,0){$i$};
 \node[above,rust] at (3.55,.06){slack $\ge p_i$};
 \draw[sea,very thick,->] (8.6,.23)--node[above,inner sep=1.9pt]{advance by $p_i$}(4.7,.23);
\end{tikzpicture}
\caption{The hop with slack can be far from $i$. Here we move the highlighted visits earlier together, using the slack only at the dashed hop.}\label{fig:move}
\end{figure}
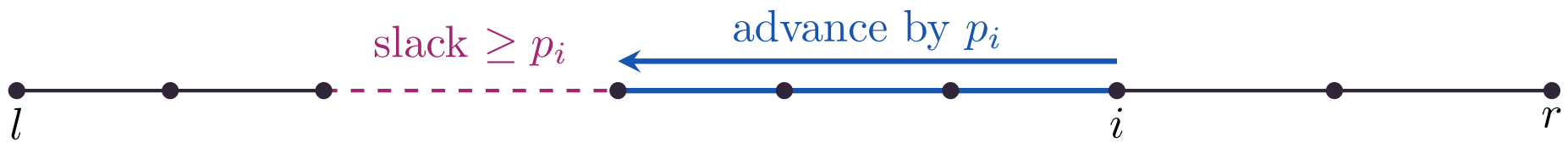
\lab{Moving one visit}
If the hop is before $i$, advance the arrival at its end and every subsequent visit through $i$ by $p_i$ (Figure~\ref{fig:move}). If it is after $i$, delay the departure from its start and every preceding visit back through $i$ by $p_i$. Every moved visit $j$ lies strictly inside $[l,r]$ and has margin $\sigma_j\ge p_i$. Only the chosen hop needs slack.

Let $E,F$ be the earliest and latest schedules of the surviving order, computed by forward and backward propagation. The move just proved gives $F_i\ge\tau_i+p_i$ or $E_i\le\tau_i-p_i$, so $\omega_i=F_i-E_i\ge p_i$ for every survivor.

\lab{Choosing all times independently}
Number the survivors from $j=1$, including the pins. For visit $i$ of rank $j$ take any time
\[
E_i+\lambda_i \omega_i,\qquad (j-1)/N\le\lambda_i\le j/N.
\]
These choices are jointly feasible. Using the same coefficient at both ends of a hop is feasible by interpolation of $E,F$. For consecutive visits, if the first is visit $i$ of rank $j$, then $\lambda_i\le j/N$, while the coefficient at the next visit is at least $j/N$; increasing it at arrival therefore preserves feasibility.

For $\omega_i=0$, we have $p_i=0$ and hence $S_i=\tau_i$. Otherwise $\omega_i$ is a positive integer. Choose $\omega_i/2<2^e\le \omega_i$. The allowed interval has length $\omega_i/N\ge2^e/N$, so it contains a point $S_i+z\,2^e/N$. Its distance from $S_i$ is at most $\omega_i+2p_i\le3\omega_i$, giving $|z|\le6N$. Finally floor all chosen times. Integer travel times and window endpoints preserve feasibility.
\end{proof}

\section*{Acknowledgement}
OpenAI's ChatGPT (GPT-6.2 and GPT-6.3) was used for research exploration, proof checking, and manuscript preparation.
The authors independently verified the results, reorganized the paper's structure, rewrote the manuscript, and take full responsibility for its content.

\bibliographystyle{apalike}
\bibliography{Routing}
\end{document}